%% file: lensing_EFTofLSS.tex
\documentclass[superscriptaddress,dvipsnames,nofootinbib,amsmath,amssymb,aps,prd,floatfix,reprint,nolongbibliography]{revtex4-2}

\input{packages}

\input{defs}

\begin{document}

\title{Constraining the two-loop EFTofLSS dark matter counterterms with weak lensing}

\author{Despoina Farakou\orcidlink{0009-0007-6862-5524}}%

\email{despoina.farakou@physics.ox.ac.uk}

\affiliation{CEICO, Institute of Physics of the Czech Academy of Sciences, Na Slovance 1999/2, 182 21, Prague, Czech Republic}%
\affiliation{%
Institute of Theoretical Physics, Faculty of Mathematics and Physics, Charles University, V Holešovičkách 747/2, 180 00 Prague 8, Czech Republic
}%
\affiliation{Department of Physics, University of Oxford, Denys Wilkinson Building, Keble Road, Oxford OX1 3RH, UK }
\author{Rodrigo Calder\'on\orcidlink{0000-0002-8215-7292}}
\email{calderon@fzu.cz}
\affiliation{CEICO, Institute of Physics of the Czech Academy of Sciences, Na Slovance 1999/2, 182 21, Prague, Czech Republic}
\author{David Alonso\orcidlink{0000-0002-4598-9719}}
\email{david.alonso@physics.ox.ac.uk}
\affiliation{Department of Physics, University of Oxford, Denys Wilkinson Building, Keble Road, Oxford OX1 3RH, UK }

\author{Constantinos Skordis\orcidlink{0000-0001-5873-4259}}
\email{skordis@fzu.cz}
\affiliation{CEICO, Institute of Physics of the Czech Academy of Sciences, Na Slovance 1999/2, 182 21, Prague, Czech Republic}%
\affiliation{Department of Physics, University of Oxford, Denys Wilkinson Building, Keble Road, Oxford OX1 3RH, UK }

\keywords{}

\begin{abstract}

We present an analysis of weak lensing observables using the two-loop Effective Field Theory of Large Scale Structure (EFTofLSS), 
using previously created
%built on 
emulators for the individual integral loop contributions, evaluated independently of their counterterm coefficients. 
We couple these loop emulators to a new, cosmology-dependent symbolic emulator for the EFT breakdown scale $k_{\rm fail}$, within a fully differentiable, JAX-based inference pipeline. Validated against mock nonlinear matter power spectra, the recovered counterterms show mild sensitivity to the assumed dark-energy dynamics (\lcdm\ versus \wowacdm) and shift systematically under baryonic feedback, indicating a partial degeneracy between the two effects.
Applied to cosmic microwave background (CMB) lensing from \planck, Atacama Cosmology Telescope, and South Pole Telescope combined with \planck~ $TT$, $TE$, $EE$, and to DES Year~3 cosmic shear, we measure the amplitude of the EFT counterterms, with constraints largely driven by the cosmic shear data. The corresponding constraints on \(S_8\) are \(0.8129^{+0.0162}_{-0.0148}\) for CMB TTTEEE+Lensing, \(0.7546^{+0.0342}_{-0.0368}\) for DES, and \(0.8270^{+0.0090}_{-0.0091}\) for their joint combination.
\end{abstract}

\maketitle
\tableofcontents

\section{Introduction} \label{sec:intro}
Spectroscopic and imaging galaxy surveys -- Dark Energy Spectroscopic Instrument (DESI) \cite{DESI:2024mwx, DESI:2025zgx, DESI:2025gwf}, the Dark Energy Survey (DES) \cite{DES:2025xii}, Kilo-Degree Survey (KiDS)~\cite{KiDS:2020ghu, Wright:2025xka}, and Hyper Suprime-Cam (HSC)~\cite{PhysRevD.108.123519}, together with the completed extended Baryon Oscillation Spectroscopic Survey (eBOSS) programme \cite{eBOSS:2020rpt,eBOSS:2021hod} -- are being joined by Euclid \cite{Euclid:2024yrr}, the Vera C. Rubin Observatory \cite{LSSTScience:2009jmu}, Nancy Grace Roman Space Telescope \cite{akeson2019widefieldinfraredsurvey} and the Spectro-Photometer for the History of the Universe, Epoch of Reionization and Ices Explorer (SPHEREx) \cite{SPHEREx:2014bgr}. Simultaneously, ground-based cosmic microwave background (CMB) experiments and their successors now measure the CMB lensing potential with comparable precision \cite{ACT:2025fju, SPT-3G:2025bzu, SimonsObservatory:2018koc, CMB-S4:2016ple}. Together, these datasets map the late-time matter distribution with precision that increasingly rivals the primary CMB anisotropies \cite{Planck:2018vyg}, and have sharpened persistent tensions within the $\Lambda$-cold dark matter (\lcdm) model. 

These include disagreement over the present-day expansion rate $H_0$ \cite{Riess_2022, Freedman_2021}; a preference among some weak-lensing and clustering probes for a lower amplitude of matter clustering, $S_8\equiv\sigma_8\sqrt{\Omega_m/0.3}$ given relative matter density $\Omega_m$ and $\sigma_8$ being the amplitude of mass fluctuations within a sphere of $8{\rm h^{-1} Mpc}$, than the \planck~Collaboration (hereafter Planck) value \cite{Planck:2018vyg}~\footnote{See for instance,~\cite{Asgari2021, Wright:2025xka, DES:2025xii, Pantos_2026}}; and the CMB lensing anomaly, with the phenomenological amplitude $A_{\rm lens}$ found $\sim2-3\sigma$ above unity in the \planck\ power spectrum \cite{DiValentino:2019qzk, Esteban:2022rjk, SPT-3G:2024atg}, a preference not reproduced by the more recent Atacama Cosmology Telescope (ACT) and South Pole Telescope (SPT-3G) data \cite{ACT:2025fju, SPT-3G:2025bzu}. Most recently, DESI baryon acoustic oscillation measurements combined with the CMB and type-Ia supernovae \cite{Brout:2022vxf, Rubin:2023ovl, DES:2024tys} have shown a preference for a time-evolving dark-energy equation of state at the $3\sigma$ level \cite{DESI:2024mwx, DESI-MG:2024, DESI:2025zgx}, independently of the assumed dark energy parametrization~\cite{DESI:2024aqx, DESI:2025fii}, although conditioned on early universe assumptions~\cite{Schoneberg:2026buf}. 
These discrepancies motivate lensing and clustering analyses precise enough to test \lcdm~at the percent level, which in turn place increasingly tight demands on theoretical modeling of the late-time matter power spectrum.

The statistical power of these surveys is concentrated on mildly nonlinear scales, where gravitational clustering has driven the matter density field beyond the reach of linear theory \cite{Bernardeau:2001qr}, so that the dominant source of systematic uncertainty is often neither instrumental nor statistical, but theoretical. Two broad strategies address this gap. The first combines $N$-body simulations with emulators such as the neural network-based BACCO~\cite{Angulo:2020vky, Arico:2020lhq}, Gaussian process-based EuclidEmulator2 \cite{Euclid:2020rfv, Nishimichi:2018etk}, or the Syren suite and its derivatives~\cite{Bartlett:2024jes,sui2024syrennewpreciseformulaelinear, Kammerer:2025dbi} created with symbolic-regression. They reproduce the fully nonlinear power spectrum to high accuracy. Still, they are calibrated over a finite grid of cosmological and baryonic-feedback models, so that their extrapolation beyond that grid, for instance to non-standard dark-energy histories, remains untested. The second approach relies on standard perturbation theory (SPT) using the Eulerian~\cite{Bernardeau:2001qr} or Lagrangian~\cite{Bouchet:1994xp} prescription, and renormalized perturbation theory~\cite{Crocce_2006}. These are comparatively cheap, analytic, and transparent in their cosmology dependence; however, their reach into the nonlinear regime is limited by the breakdown of the perturbative expansion at the nonlinear scale $k_{\rm NL}$.  

The effective field theory of large-scale structure (EFTofLSS) extends the predictive reach of perturbation theory by introducing an effective stress tensor that encodes the backreaction of unresolved short-scale dynamics onto long-wavelength modes \cite{Baumann:2010tm, Carrasco:2012cv, Hertzberg:2012qn, Senatore:2014via, Senatore_Lectures}. This backreaction appears in the power spectrum as a series of counterterms, whose amplitudes are free parameters of the large-scale theory. While the EFTofLSS is also expected to break down at $k_{\rm NL}$, it is more reliable and closer to the nonlinear power spectrum than SPT at a given loop order. Generally, its validity is bounded by the failure scale $k_{\rm fail}$, where the EFT prediction no longer accurately reproduces the nonlinear power spectrum. At two-loop order, the number of independent counterterms grows substantially, and in most analyses their redshift dependence is fixed \emph{a priori} to a scaling calibrated against $N$-body simulations. This choice imports assumptions about the same short-scale physics the counterterms parametrize. Moreover,  its validity away from \lcdm, or when baryonic feedback is important, remains largely unexplored. The hints from DESI that dark energy might be dynamical make such a choice even more consequential: an evolving $w(z)$ alters the growth history and, with it, the nonlinear power spectrum at the percent level, so that a counterterm time dependence calibrated on \lcdm~ simulations, much like the emulators discussed above, may not carry over. Weak lensing is particularly sensitive to this choice. Because the lensing kernel integrates the matter power spectrum over a broad range of redshifts, the assumed redshift dependence of the counterterms directly shapes the observable, a feature that recent two-loop EFTofLSS analyses of lensing observables have begun to exploit \cite{Saraivanov:2026sxc,2026arXiv260630713I,2025arXiv251018981D,2026arXiv260328761C}.

In this work, we relax the assumption of a fixed counterterm time dependence. We build on the previously developed \symeft emulators~\cite{Farakou:2025tuq} for the individual two-loop EFTofLSS integral contributions, evaluated independently of the counterterm coefficients they multiply; this separation lets us treat the redshift evolution of the counterterms as an arbitrary free function at negligible additional computational cost. 

We combine these loop emulators with a new, cosmology-dependent symbolic emulator for the breakdown scale $k_{\rm fail}$, replacing a fixed, conservative scale cut with one that preserves more of the available information.
We rely on \syren \cite{Bartlett:2024jes,sui2024syrennewpreciseformulaelinear} for the linear and nonlinear matter power spectrum within a fully differentiable, JAX-based inference pipeline, which we interfaced with the Cosmic Linear Anisotropy Solving System (\class) Boltzmann code and Code for BAYesian Analysis (\Cobaya).

We validate this framework against mock nonlinear matter power spectra, quantifying the sensitivity of the recovered counterterms to dark-energy dynamics (\lcdm\ versus \wowacdm) and to baryonic feedback, before adopting a power-law parametrization for their redshift evolution. 

\begin{figure}[!htbp]
    \centering
    \includegraphics[width=\linewidth]{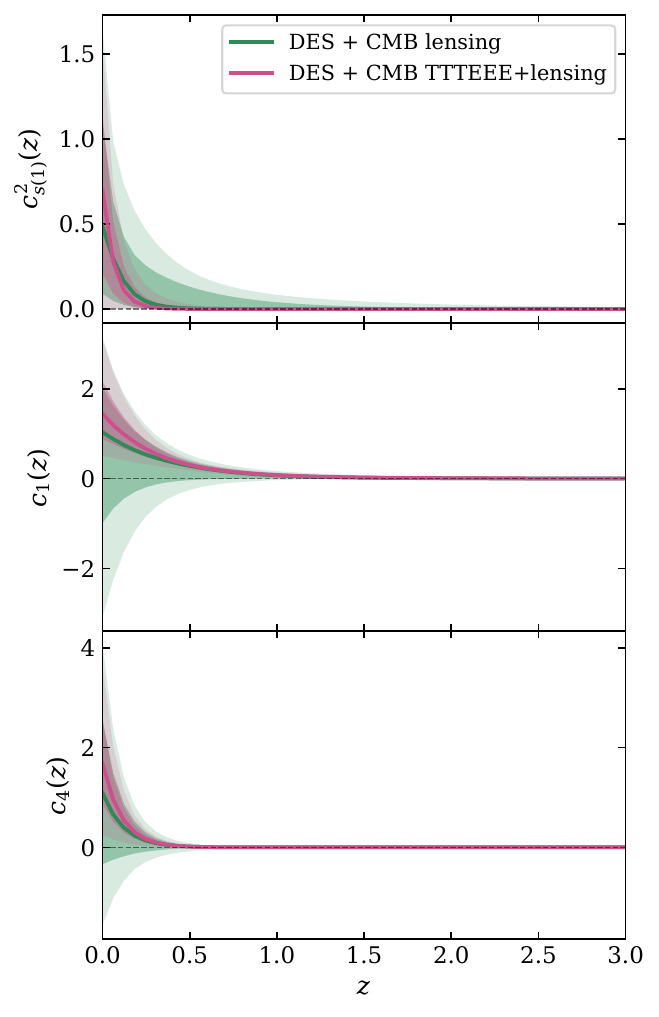}
    \caption[]{Posterior distributions of 2-loop EFTofLSS counterterms $c_{s(1)}^2(z)$, $c_1(z)$, and $c_4(z)$, from the joint analysis of DES Y3 + CMB TTTEEE+lensing likelihood (pink) and DES Y3 + CMB lensing likelihood (green), assuming a power law for their redshift dependence (\cref{counterterm_time}). We plot the medians and the $1\sigma$ and $2\sigma$ bands.}
    \label{fig:c_z}
\end{figure}

We then apply the pipeline to CMB lensing combined with temperature and polarisation data, as well as cosmic shear data. In Fig.~\ref{fig:c_z}, we present the redshift evolution of the three counterterms $c_{s(1)}^2(z)$, $c_1(z)$, and $c_4(z)$. We parametrize the counterterms in redshift with a single power law of the linear growth factor and fit the coefficients to the combined likelihood of CMB TTTEEE+lensing plus DES Y3 data and CMB lensing plus DES Y3 data.

The remainder of the paper is organized as follows. In Sec.~\ref{sec:analysis}, we describe the EFTofLSS framework, introduce the parametrizations adopted for the redshift evolution of the EFT counterterms, and define the validity scale $k_{\rm fail}$. We also summarise the weak-lensing observables and the inference framework used throughout the analysis. In Sec.~\ref{sec:pk_mocks} we perform various validation tests on our pipeline. We first describe our mock data generation method for the nonlinear matter power spectrum $P(k)$ and the cosmic shear angular power spectrum $C_\ell$.
We then investigate both evolving dark-energy cosmologies and the impact of baryonic feedback on the inferred EFT counterterms. We also assess the sensitivity of our results to the maximum multipole $l_{max}$ included in our analysis, as well as to noise in the cosmic shear mock data.
In Sec.~\ref{sec:results} we apply the framework to weak lensing real data, 
probing the integrated matter distribution along the line of sight. Finally, in Sec.~\ref{sec:discussion}, we summarise our main results and discuss the framework's limitations and possible extensions.

\section{Analysis Setup}

\label{sec:analysis}
\subsection{EFTofLSS at 2-loops}
\subsubsection{Overview of EFTofLSS at 2-loops}
In standard cosmology, the evolution of large-scale structure is modeled by treating dark matter as a perfect fluid in a homogeneous and isotropic background. The continuity, Euler, and Poisson equations govern the dynamics. At the linear level, these equations describe the growth of density perturbations, $\delta_1(k,z)$ \citep{dodelson_2020_modern}. To quantify the statistical properties of these fluctuations, we use the power spectrum, $P(k, z)$, which is defined as the two-point correlation function in Fourier space:
\begin{align} 
\langle \delta(\vec{k},z) \delta(\vec{k}',z)\rangle = P(k,z) \delta^{(3)}\left(\vec{k} + \vec{k}'\right).
\end{align}
The linear power spectrum is similarly defined by $\langle \delta_1(\vec{k},z) \delta_1(\vec{k}',z)\rangle = P_{11}(k,z) \delta^{(3)}\left(\vec{k} + \vec{k}'\right) $. 

To account for non-linearities, Standard Perturbation Theory (SPT) uses a perturbative expansion of the density and velocity fields, deriving the $n$-th-order corrections through recursive kernels \citep{Bernardeau:2001qr}. While SPT captures the initial stages of nonlinear growth, it assumes a ``dust'' model—a pressureless perfect fluid. This assumption fails to account for the effective pressure and viscosity that emerge on small scales due to shell-crossing and virialization. From the perspective of large-scale observables, these small-scale processes make dark matter behave as an imperfect fluid, and neglecting them makes the loop integrals in SPT sensitive to ultraviolet (UV) modes, leading to divergences at nonlinear scales. 

To address these limitations, the Effective Field Theory of Large-Scale Structure introduces a smoothing (or filtering) of the fluid equations at a high-frequency cutoff \citep{Baumann:2010tm, Carrasco:2012cv}. This coarse-graining procedure effectively integrates out the complex, nonlinear short-distance physics.

An effective stress tensor in the Euler equation captures the backreaction of these small-scale fluctuations on the large-scale dynamics. This tensor characterizes the dark matter as an effective fluid with specific properties—such as a non-zero sound speed—which act as counterterms. These terms renormalize the theory, cancel the UV divergences of SPT, and provide a theoretically consistent description of the power spectrum into the mildly nonlinear regime.
Once the EFTofLSS expansion is laid out, including the counterterms,
 it is necessary to perform IR-resummation, which non-perturbatively incorporates large-scale displacements~\citep{Senatore:2014via}.
The final resummed power spectrum is then given as a sum of the relevant loop terms, times a kernel that accounts for the order of resummation. Schematically, each term in the resulting expansion takes the form $\sim {\cal C}^n \IR{k^{2m} P^{(X_C)}_{{\rm L-loop}}}{N}$ where $N$ is the resummation order which depends on the kernel, $L$ is the loop order before resummation (with $P_{0-loop}$ being the linear power spectrum $P_{11}$), ${\cal C}^n$ are possible counterterms to some power $n$ (if $n=0$ one is dealing with the SPT part), and $(X_C)$ denotes possible counterterm-specific terms (and is omitted otherwise), see \cite{Farakou:2025tuq}.

The IR resummed~\cite{Senatore:2014via} power spectrum of EFTofLSS at 1-loop order takes the form
\begin{align}
P^{ \rm EFT}_{\rm 1-loop}(k, z) & =   P^{\rm SPT}_{\rm 1-loop }(k, z)  +  P_{c_s}(k,z),
\label{1loop_EFT}
\end{align}
where the first term is the IR-resummed SPT contributions $ P^{\rm SPT}_{\rm 1-loop }(k, z)=\IR{P_{11}(k,z)}{1}  + \IR{P_{\rm 1-loop}(k,z)}{0}$, and $ P_{c_s}(k,z)$ is the EFTofLSS counterterm given by the sound speed $c^2_{s(1)}(z)$ as
\begin{equation}
P_{c_s}(k,z)=-2(2\pi)  [D(z)]^2  c^2_{s(1)}(z) \; \IR{k^2P_{11}}{0}.
\label{1loop_cs}
\end{equation}
At 2-loop order, the power spectrum receives three more counterterms,  $c_{s(2)}^2$, $c_1$, and $c_4$, and is given by~\citep{Carrasco:2013mua, Carrasco:2013sva, Foreman:2015lca}
\begin{align}
& P^{\rm EFT}_{\rm 2-loop }(k, z)=
  P^{\rm SPT}_{\rm 2-loop}(k, z) 
\nonumber
\\
&
+ (2 \pi) c_{s(1)}^2 \left(  \IR{P_{\rm 1-loop}^{\rm (cs)}(k, z)}{0} -2 \IR{k^2 P_{11}(k, z)}{1} \right)
\nonumber
 \\
& 
-2(2 \pi) c_{s(2)}^2\IR{k^2 P_{11}(k, z)}{0}
+(2 \pi) c_1 \IR{P_{\rm 1-loop}^{\rm (quad)}(k, z)}{0}
\nonumber
\\
& +(2 \pi)^2 \left[ \left(c_{s(1)}^2\right)^2\left(1+\frac{2\zeta+5}{4\zeta+5}\right) +2  c_4 \right] \IR{k^4 P_{11}(k, z)}{0},
\label{2loop_EFT}
\end{align}
where  $P^{\rm SPT}_{\rm 2-loop}(k, z)=\IR{P_{11}(k, z)}{2} + \IR{P_{\rm 1-loop}(k, z)}{1} + \IR{P_{ \rm 2-loop}(k, z)}{0} $.
In \citep{Foreman:2015lca}, it is shown that $\zeta = 3$ is a good approximation motivated by scaling-universe arguments, and that $c^2_{s(2)}$ is negligible when using the UV-improved two-loop integrand \citep{Foreman:2015lca} and may therefore be set to zero. We adopt both of these choices in our analysis.

To evaluate the EFTofLSS loop corrections in Eq.~\eqref{2loop_EFT}, we use the analytical approximations obtained via symbolic regression \symeft\github{https://github.com/despf/symEFT}, as presented in \citep{Farakou:2025tuq}.
By replacing the computationally intensive numerical integrals typically required for 2-loop calculations with these analytical expressions, we significantly reduce evaluation time.

\subsubsection{Time-dependence of the EFT counterterms}
\label{counterterm_time}

Since the EFT counterterms encode the cumulative effect of nonlinear gravitational evolution, they are expected to evolve in time. A phenomenological description expresses them as a function of the linear growth factor, since linear density perturbations also evolve with it. A general parametrization is given by \citep{Foreman:2015lca}

\begin{align}\label{eq:ct-evolution}
    c_{s(1)}(z)&=A_{\rm cs}D_1(z)^{\alpha_{\rm cs}}+B_{\rm cs}D_1(z)^{\beta_{\rm cs}}~,\\
    c_{1}(z)&=A_1D_1(z)^{\alpha_1}+B_1D_1(z)^{\beta_1}\nonumber~,\\
    c_{4}(z)&=A_4D_1(z)^{\alpha_4}+B_4D_1(z)^{\beta_4}\nonumber~,
\end{align}
where the growth factor is normalized at $z=0$.
We considered three increasingly complex parametrizations for the redshift evolution of these counterterms. When tested on mock data, the constant counterterm case \textemdash corresponding to $B_{\rm cs} = B_1 = B_4=\alpha_{\rm cs} = \alpha_{1} = \alpha_4 = 0$ in Eq.~\eqref{eq:ct-evolution}\textemdash was unable to recover the input cosmological parameters, resulting in biased posterior distributions, with $\gg5\sigma$ shifts away from the ground truth. The fully general case, where all 12 coefficients in \cref{eq:ct-evolution} are free to vary, is too permissive and resulted in posteriors for the counterterms that were entirely prior-dominated. We found that a single power law is flexible enough to yield unbiased posterior estimates when tested on mocks; see Fig.~\ref{fig:1pl_w0wa} \lcdm\ contours. 
Therefore, we adopted that as our baseline, and fix $B_{\rm cs}=B_1=B_4=0$ in what follows. 

\subsubsection{Determining the maximum \tpdf{$k$}}

To quantify the validity of EFTofLSS, we define a failure scale, $k_{\rm fail}$, at which the model can no longer reproduce the nonlinear matter power spectrum. In this work, we define $k_{\rm fail}$ as the maximum wavenumber where the relative error between our model and the nonlinear emulator remains below $3\%$. This threshold is chosen to match the precision of the \syren emulator~\citep{sui2024syrennewpreciseformulaelinear}.

For each cosmology, we determine the best-fit set of ($c^2_{s}$, $c_1$, and $c_4$) at each redshift $z$.
We use the \texttt{differential\_evolution} algorithm from the \texttt{scipy.optimize} module, which is stochastic in nature. This global optimization method lets us find the best-fit EFTofLSS parameters ($c^2_{s}$, $c_1$, and $c_4$) while iterating over wavenumbers. 

As a first approach, we estimate the nonlinear scale $k_{\rm NL}$ per cosmology, which is defined here as
\begin{align}
    \frac{k^3_{\rm NL}(z)P_{\rm lin}(k_{\rm NL},z)}{2\pi^2 }=1,
\end{align}
and corresponds to the scale at which linear PT becomes of order one and is an estimate of when nonlinearities become important.
We introduce an amplitude $A_{\rm fit}$, defined as
\[k^{\rm fit}_{\rm max}(z)=A_{\text{fit}}k_{\rm NL}(z),\]
where $k^{\rm fit}_{\rm max}(z)$ is the maximum mode $k$ in our fit.
We increase the amplitude $A_{\rm fit}$ until we find the maximum $k_{\text{fail}}(z)$ per cosmology for which the power spectrum relative error remains under $3\%$. In Appendix \ref{k_fail}, we describe the fitting procedure and present a symbolic emulator for $k_{\rm fail} (\Ast,\Omega_m, \Omega_b, h, n_s, z)$. 

\subsection{Weak gravitational lensing}

Weak lensing contains information about both linear and nonlinear structure formation through the integrated lensing potential. CMB lensing probes the matter distribution over a wider redshift range, while cosmic shear is primarily sensitive to low-redshift structures. 

\subsubsection{Pipeline}

\begin{figure}
\centering

\resizebox{\columnwidth}{!}{%
\begin{tikzpicture}[
    node distance=0.9cm,
    box/.style={
        rectangle,
        draw,
        rounded corners,
        align=center,
        minimum width=4cm,
        minimum height=0.8cm
    },
    decision/.style={
        diamond,
        draw,
        aspect=2,
        align=center
    },
    arrow/.style={-{Latex}, thick}
]

% \node[box] (class) {CLASS};
\node[box] (linear)
{ $P_{\rm linear}(k,z), D(z)$ (Boltzmann solver or emulator)};
\node[box, below=of linear] (eft)
{One- or two-loop \symeft};
\node[decision, below=of eft] (decision)
{$k\leq k_{\rm fail}(z)$?};

\node[box, below left=1.2cm and 1.3cm of decision] (valid)
{Use EFTofLSS};
\node[box, below right=1.2cm and 1.3cm of decision] (invalid)
{Use $A_{\rm syren}P_{\rm syren-new}$\\or a small positive value};

\draw[arrow] (linear) -- (eft);
\draw[arrow] (eft) -- (decision);
\draw[arrow] (decision) -- node[left] {yes} (valid);
\draw[arrow] (decision) -- node[right] {no} (invalid);
% \draw[arrow] (invalid) -- (syren);

\end{tikzpicture}%
}

\caption[Flowchart of the EFTofLSS and \syren\ implementation in CLASS.]
{Flowchart of \symeft and \syren\ implementation in CLASS.}
\label{fig:class_symEFT_pipeline}
\end{figure}
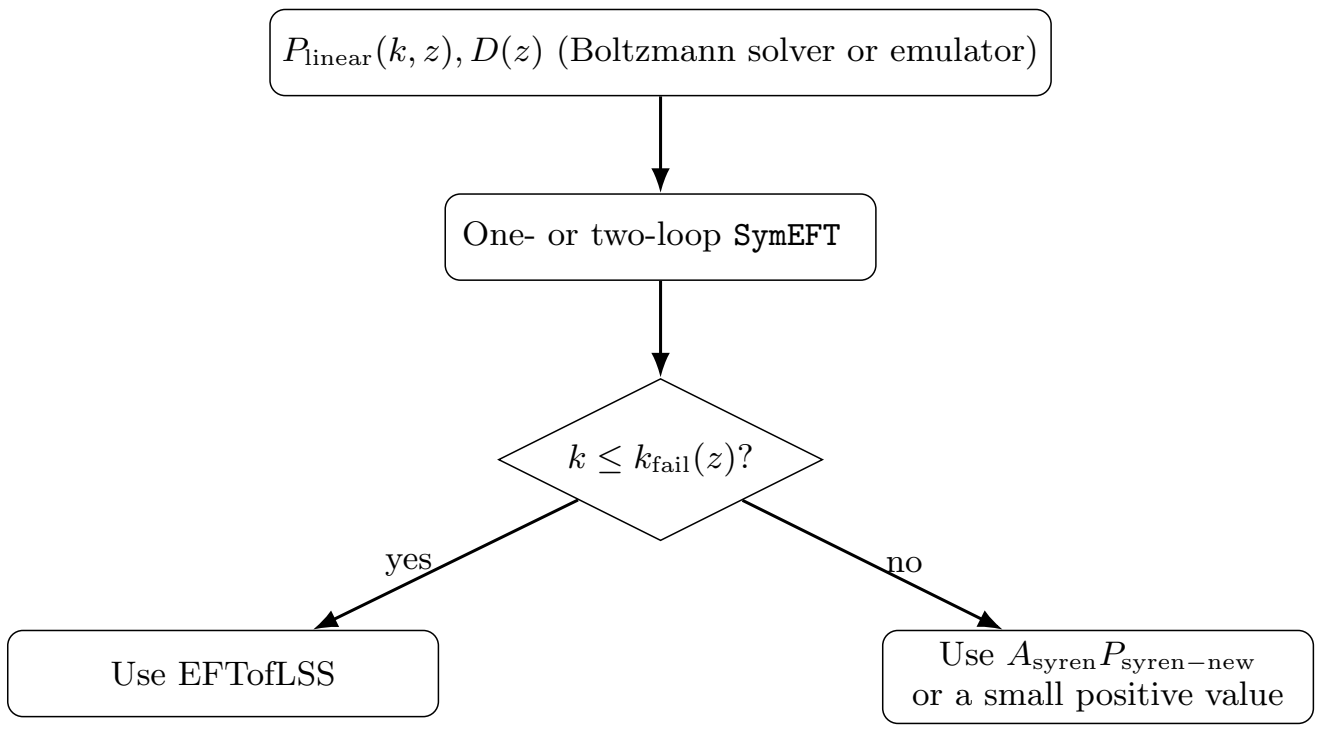

The analytical nature of the \symeft and \syren emulators allows efficient incorporation into Boltzmann solvers after translating the symbolic expressions into C. We implement the emulator in the CLASS code by extending the nonlinear module that computes the matter power spectrum. Specifically, we modify the files \texttt{fourier.c}, \texttt{fourier.h}, \texttt{input.c}, and \texttt{input.h} to include the EFT parameters and the corresponding nonlinear prescriptions.

Our modified version of CLASS provides the following nonlinear options:
[\texttt{`syren-new'}, \texttt{`1loop\_spt'}, \texttt{`1loop\_eftoflss'}, \texttt{`2loop\_spt'}, \texttt{`2loop\_eftoflss'}].
For the two-loop EFTofLSS implementation, the emulator predicts the nonlinear power spectrum up to a maximum redshift determined by the calibration of the symbolic models. Because the emulator factorizes the redshift dependence analytically, the numerical evaluation remains stable over the full calibrated redshift range.

We additionally implement an option,
\texttt{kfail\_approximation},
which determines how the calculation is treated beyond the EFT validity scale. When enabled, the code evaluates the analytical approximation for the breakdown scale,
\(k_{\rm fail}(z)\),
using the symbolic emulator in~\eqref{eq:kfail_emulator}. This approximation is calibrated for \(z\le3\); for higher redshifts we fix $k_{\rm fail}(z)=k_{\rm fail}(3)$.

Finally, we introduce the option
\texttt{syren\_approximation},
which allows the \syren\ emulator to be used beyond the EFT validity scale. When enabled, the emulator prediction replaces the EFTofLSS calculation for \(k>k_{\rm fail}\). The overall amplitude of this contribution is controlled by the nuisance parameter
\texttt{A\_syren},
whose default value is unity and which can optionally be varied during the MCMC analysis. In Fig.~\ref{fig:class_symEFT_pipeline}, we present the pipeline flow used for the weak lensing analyses.
For \(k>k_{\rm fail}\) and $z>3$, it falls back to the linear power spectrum.
We additionally discard samples for which the counterterm values lead to a negative power spectrum at any scale, as this would be unphysical.

\subsubsection{CMB lensing}
The CMB radiation is lensed by the large-scale structure between the observer and the last scattering surface. This remapping modifies the observed temperature and polarisation anisotropies, and the correlation functions $C^{TT}_l$, $C^{TE}_l$ and $ C^ {EE}_l$.
The lensing potential in the direction $\hat{\mathbf{n}}$ is given by

\begin{equation}
\label{eq:lensing_potential}
\phi(\hat{\mathbf{n}})
=
-2
\int_{0}^{\chi_*}
d\chi\,
\frac{f_K(\chi_*-\chi)}
{f_K(\chi_*)f_K(\chi)}
\,
\Phi\!\left(\chi\hat{\mathbf{n}},\eta_0-\chi\right),
\end{equation}

where $\chi_*$ is the comoving distance to the last scattering surface, $f_K(\chi)$ is the comoving angular diameter distance, and $\Phi$ is the gravitational potential.

Using the Limber approximation \cite{1953ApJ...117..134L}, the lensing potential power spectrum can be written as

\begin{equation}
\label{eq:cl_phiphi}
C_\ell^{\phi\phi}
=
\frac{8\pi^2}{\ell^3}
\int_{0}^{\chi_*}
d\chi\,
\frac{(\chi_*-\chi)^2}
{(\chi_*\chi)^2}
P_{\Phi}\!\left(\frac{\ell}{\chi},\eta_0-\chi\right),
\end{equation}

where $P_{\Phi}(k,\eta)$ is the power spectrum of the gravitational potential. The potential is related to the matter density fluctuations through the Poisson equation \(\Phi=-\frac{4\pi G a^2}{k^2}\bar\rho_m \delta (k,z)\).

% \subsubsection{Phenomenology}

\begin{figure*}[!htbp]

    % \subfloat[$C_\ell^{\phi\phi}$]{
        \includegraphics[width=\textwidth]{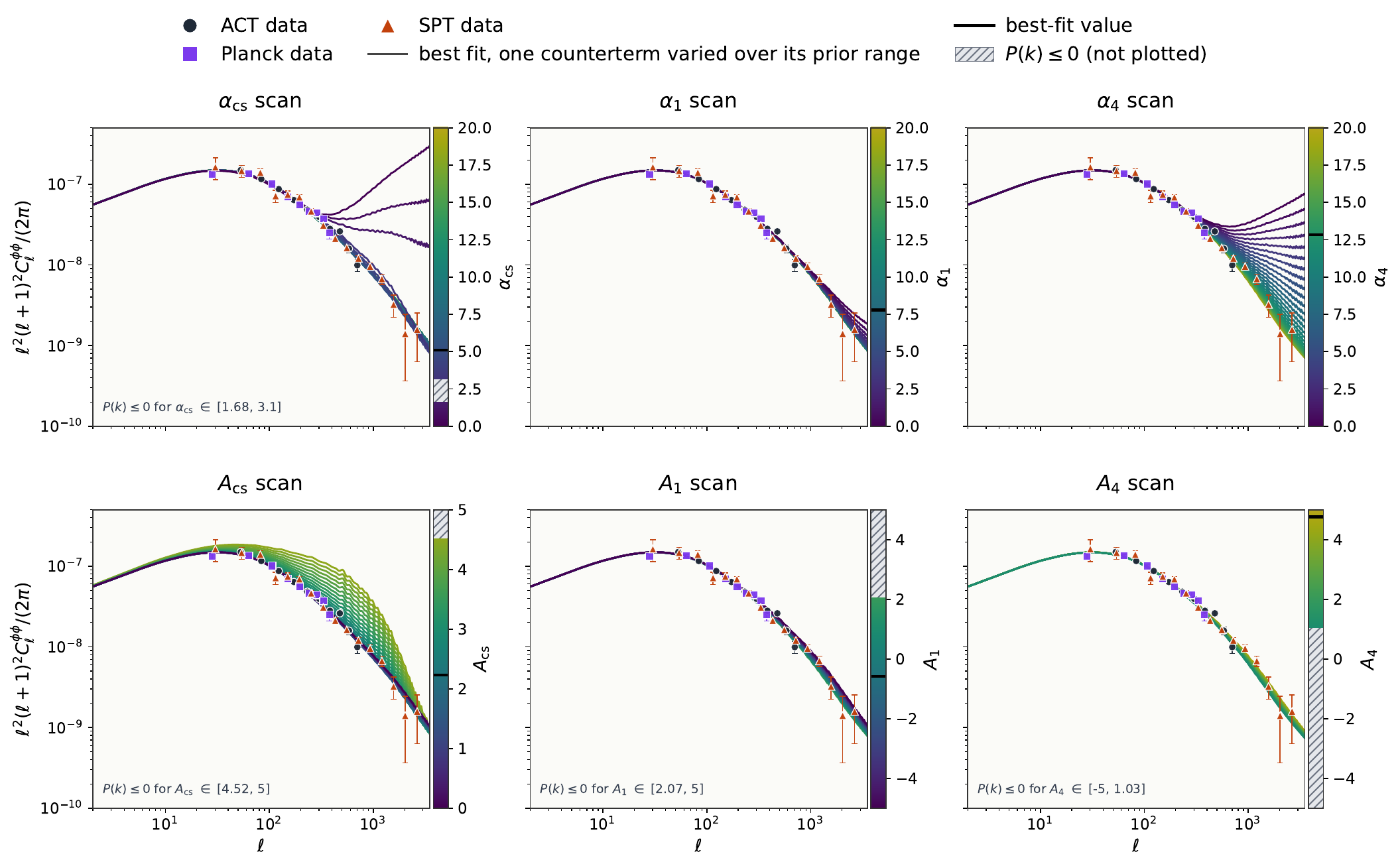}
        \label{fig:lensing_Cl_1pl}

    \caption[Lensing potential power spectrum, $C_\ell^{\phi\phi}$ and $P(k)$, for different values of the EFT counterterms.]{\textit{CMB lensing data.} Lensing potential power spectrum, $C_\ell^{\phi\phi}$, for different values of the EFT counterterms. In each panel, only the parameter indicated by the color scale is varied. For each scanned parameter, we fix the rest to their best-fit values. }
    \label{fig:1pl_Cl_phiphi_counterterms}
\end{figure*}

We first present CMB lensing predictions from our modified CLASS pipeline. Figure~\ref{fig:1pl_Cl_phiphi_counterterms} shows how the lensing potential power spectrum, $C_\ell^{\phi\phi}$, depends on the EFT counterterms.
The cosmological parameters are fixed to their best-fit values inferred from the CMB lensing posterior distribution of our analysis for the combined ACT DR6 \cite{ACT:2023kun,ACT:2023dou,ACT:2023ubw}, SPT-3G \cite{SPT-3G:2024atg}, and Planck NPIPE PR4 \cite{Carron:2022eyg} data sets. To isolate the effect of each EFT parameter, only one counterterm parameter is varied at a time. When varying the amplitude of a given counterterm (for instance, $A_{cs}$), we fix its corresponding power-law index (for instance, $\alpha_{cs}$) to its best-fit value. Conversely, when varying the power-law index, we fix the corresponding amplitude to its best-fit value ($A_{cs}$). 
All remaining EFT parameters are also held fixed at their best-fit values.

Increasing $A_{cs}$ suppresses the nonlinear matter power spectrum at mildly nonlinear scales, as the sound-speed counterterm $\sim -c_{s(1)}^2\IR{k^2 P_{11}(k, z)}{1}$ acts as an effective pressure, damping small-scale fluctuations. For sufficiently large values, however, other two-loop terms dominate, and the net effect reverses, enhancing the power spectrum and consequently increasing $C_\ell^{\phi\phi}$.
We notice that for $a_{cs} \in [1.68, 3.1]$, for example, the power spectrum becomes negative at some scales, so we exclude these values in the grey band of the colour bar. We note that this range is specific to the fixed counterterm and cosmology values used here.

\subsubsection{Cosmic shear }

Cosmic shear probes the projected matter distribution through the weak gravitational lensing of background galaxies. Under the Limber approximation, the tomographic cosmic shear angular power spectrum is given by \citep{Garc_a_Garc_a_2024}

\begin{equation}
C_{\ell}^{ij}
=
G_{\ell}^{2}
\int \frac{d\chi}{\chi^{2}}
\,q_i(\chi)\,q_j(\chi)\,
P_{\rm mm}\left(k=\frac{\ell+1/2}{\chi},\,z(\chi)\right).
\label{cl_des}
\end{equation}
where \(P_{\rm mm}(k,z)\) is the nonlinear matter power spectrum, \(\chi\) is the comoving distance, and the superscripts \(i\) and \(j\) denote the tomographic redshift bins.

The lensing kernel, describing the sources, is

\begin{equation}
q_{i}(\chi)
=
\frac{3}{2}H_0^2\Omega_m
\frac{\chi}{a(\chi)}
\int_{z(\chi)}^{\infty}
dz'\,
p_i(z')
\frac{\chi(z')-\chi}{\chi(z')}.
\end{equation}
where \(p_i(z)\) is the redshift distribution of source galaxies in the \(i\)-th tomographic bin, with $G_{\ell}$ defined as

\begin{equation}
G_{\ell}
=
\sqrt{\frac{(\ell+2)!}{(\ell-2)!}}\,
\frac{1}{(\ell+1/2)^2}.
\end{equation}

Another effect to account for is intrinsic alignment \cite{Lamman_2024}. That is, galaxy shapes correlate because they align with the preferred directions of the local cosmic web, driven by tidal forces and gravitational accretion \cite{Troxel_2015}.
In our analysis, we adopt the so-called nonlinear alignment model (NLA) \cite{hirata2010intrinsicalignmentlensinginterferencecontaminant}, in which galaxy shapes are linearly related to the local tidal tensor. We parametrize the amplitude of the proportionality constant relating both quantities as done in past analyses \cite{Abbott_2018, Troxel_2018}:

\begin{equation}
A_{\rm IA}(z) = A_{{\rm IA},0} \left( \frac{1+z}{1+z_0} \right)^{\eta_{\rm IA}}\frac{0.0139\,\Omega_m}{D(z)},
\end{equation}
where $A_{IA,0}$ and $\eta_{IA}$ are free parameters with a flat prior distribution $A_{IA,0}=[-5,5]$ and $\eta_{IA}=[-5,5]$. The intrinsic alignment contribution is described by the kernel
\begin{equation}
q_{{\rm IA},i}(\chi) = - A_{\rm IA}(z)\, p_i(z)\, \frac{dz}{d\chi}.
\end{equation}
In the nonlinear alignment model, this contribution is incorporated into Eq.~\eqref{cl_des} by replacing the lensing kernel $q_i(\chi)$ with
\begin{equation}
q_i^{\rm eff}(\chi)=q_i(\chi)+q_{{\rm IA},i}(\chi).
\end{equation}
The product of the effective kernels accounts for the gravitational lensing (GG), gravitational-intrinsic (GI and IG), and intrinsic-intrinsic (II) correlations. We implement these contributions using the Core Cosmology Library (CCL) \citep{Chisari_2019}.

\section{Pipeline Validation}
\label{sec:pk_mocks}

We first validate our analysis pipeline using simulated data with known ground truth. We generate mock measurements of the (nonlinear) matter power spectrum and cosmic shear, considering several sources of systematics that can bias our results when analyzing real data. First, we present our methodology for generating the mock data, and then use it to test various effects, including the impact of dynamical dark energy and baryonic feedback models. We also address the effect of the maximum multipole $\ell_{\rm max}$ included in our analysis and the effect on noise in our data. 

We derive all our constraints with 
Bayesian parameter inference using the public framework \texttt{Cobaya} \citep{Torrado:2020dgo}. 
% Cobaya provides a modular interface for cosmological parameter estimation by combining theoretical predictions with observational likelihoods. 
Throughout this work, we employ its adaptive Metropolis--Hastings Markov Chain Monte Carlo (MCMC) sampler to explore the posterior distribution of the cosmological and EFT parameters. 
% We implement the EFTofLSS prediction described in the previous section within the Cobaya framework by constructing a custom likelihood. 
At each point in parameter space, Cobaya evaluates the theoretical matter power spectrum using \symeft, computes the corresponding observables, and compares them with either the mock data or the observational datasets described below. The resulting likelihood is then used to guide the MCMC exploration of the posterior distribution. We assess the convergence of the Markov chains using the Gelman--Rubin \cite{1992StaSc...7..457G} convergence statistic, requiring $R-1<0.01$ for all sampled parameters.

For analyses involving CMB observations, we make use of the publicly available Cobaya implementations of the Planck and ACT likelihoods. The EFTofLSS likelihood developed in this work is incorporated as an additional likelihood module, allowing it to be combined consistently with the standard cosmological datasets.

\subsection{Generating Mock measurements}

\subsubsection{Mock \tpdf{$P(k)$}}
Before applying the analysis to observational data, we validate the inference pipeline using mock measurements of the nonlinear matter power spectrum generated with the \syren emulator \citep{Sui:2024wob, Kammerer:2025dbi}. We consider ten redshift bins, linearly spaced over $0 \leq z \leq 3$, and evaluate the matter power spectrum at 50 logarithmically spaced wavenumbers in the interval $0.01 \leq k \leq 3.3\,h\,{\rm Mpc}^{-1}$ for each redshift bin. This produces an initial set of 500 mock power-spectrum measurements.

We create noiseless mock data of the matter power spectrum for the fiducial cosmology with \syren~emulator \citep{Sui:2024wob,Kammerer:2025dbi}, $P_{\rm NL}(k,z;\boldsymbol{\theta}_{\rm fid})$. This emulator has been trained on a suite of high-resolution N-body simulations spanning both $\Lambda$CDM and evolving dark energy. The resulting mock data thus accurately capture the nonlinear clustering predicted by N-body simulations, allowing us to test our EFT framework against the observed mock spectrum $P_{\rm mock}(k,z)= P_{\rm NL}(k,z;\boldsymbol{\theta}_{\rm fid})$.

The likelihood compares these mock measurements with the two-loop \symeft prediction; assuming independent Gaussian uncertainties, the log-likelihood, or $\chi^2=-2\ln\mathcal{L}$, is written as
\begin{equation}
    \chi^2
    =
    \sum_z
    \sum_{k<k_{\rm fail}(z,\boldsymbol{\theta})}
    \left[
        \frac{
            P_{\rm \symeft}(k,z;\boldsymbol{\theta})
            -
            P_{\rm mock}(k,z)
        }{
            \sigma_P(k,z)
        }
    \right]^2.
    \label{eq:likelihood}
\end{equation}
where the uncertainty assigned to each data point is
\begin{equation}
    \sigma_P(k,z)
    =
    f_{\rm noise}\left| P_{\rm NL}(k,z;\boldsymbol{\theta}_{\rm fid})\right|
    \sqrt{
        1+\frac{1}{k\,V_z^{1/3}}
    },
\end{equation}
with a fractional noise amplitude $f_{\rm noise}=0.05$ and an effective volume
$V_z=1\,(h^{-1}{\rm Gpc})^3$ for each redshift bin. 

At every point in parameter space, the maximum wavenumber included in the likelihood is determined using the symbolic approximation
$k_{\rm fail}(z,\boldsymbol{\theta})$. Consequently, although the mocks are initially generated up to
$k=3.3\,h\,{\rm Mpc}^{-1}$, only scales satisfying
$k<k_{\rm fail}$ are used in the parameter inference. This ensures that the likelihood is restricted to the range over which the two-loop EFTofLSS model is expected to remain reliable.

\subsubsection{Mock cosmic shear \tpdf{$C_\ell$}}

We first validate the cosmic-shear pipeline using synthetic DES Y3 measurements. We generate the baseline mock signal using the \syren nonlinear matter power spectrum evaluated at the fiducial cosmology, with and without baryonic feedback or intrinsic alignments. We adopt the DES Y3 covariance matrix and generate mock data according to $\mathbf{d}_{\rm mock}=\mathbf{C}_{\ell}^{\rm fid}$ and $
\operatorname{Cov}(\mathbf d_{\rm mock})=\mathbf C_{\rm DES}$.
This provides controlled validation of the inference pipeline, so any displacement in the recovered cosmological parameters can be attributed to differences between nonlinear modeling prescriptions rather than to the specific realization of the mock data.

\subsection{Stability of the constraints}

\subsubsection{Dynamical Dark Energy}
\label{subsec:dde}

\begin{figure*}%[!t]

    \subfloat[Counterterms]{
        \includegraphics[width=0.49\textwidth]{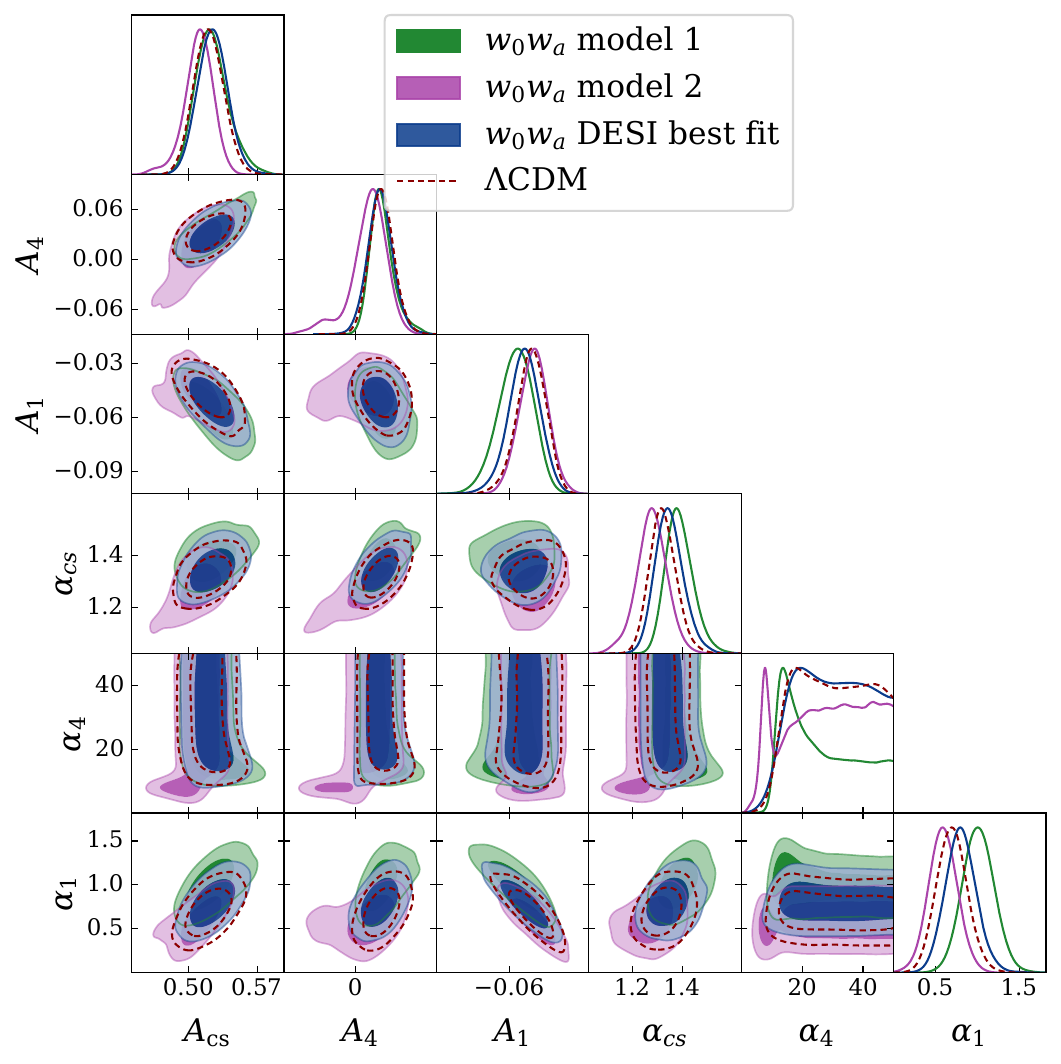}
        \label{fig:cosmo_1pl}
    }
    \hfill
    \subfloat[Cosmological parameters]{
        \includegraphics[width=0.46\textwidth]{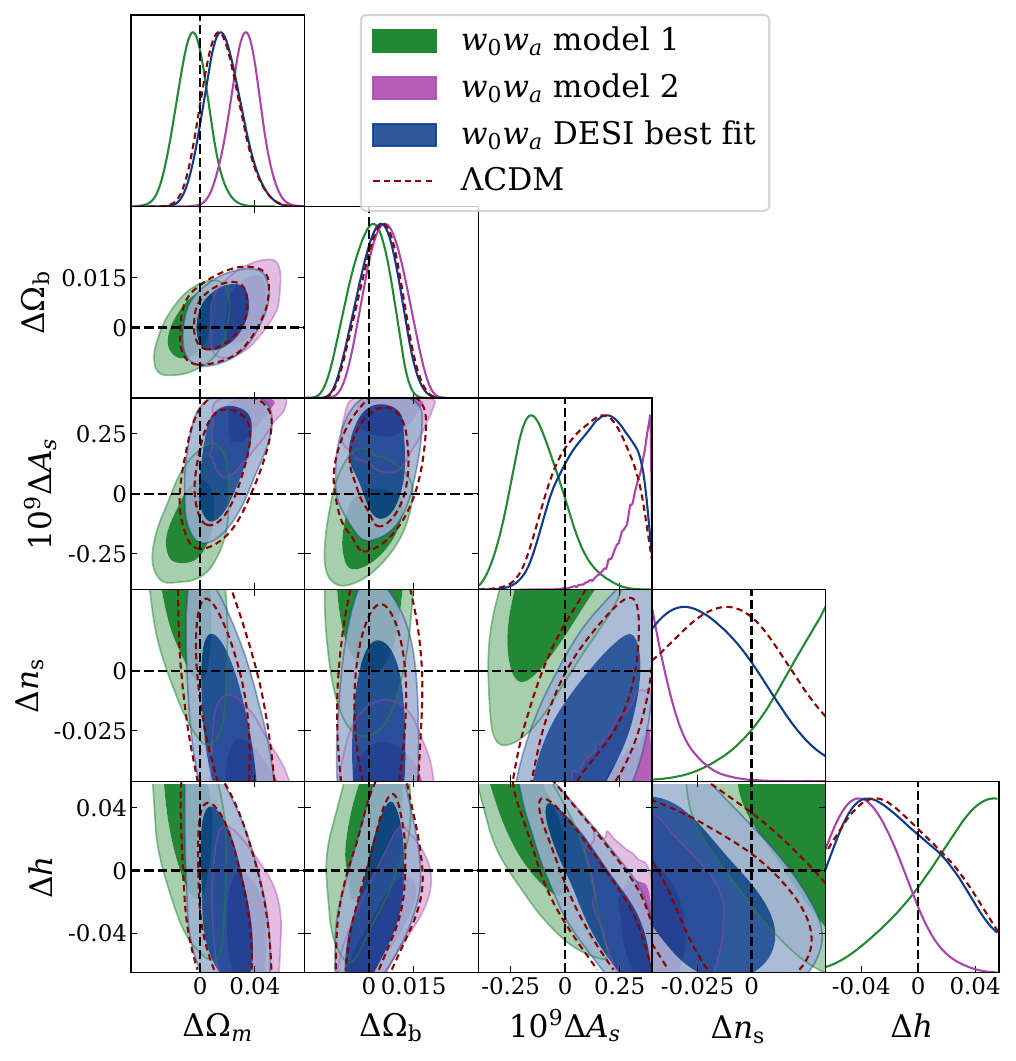}
        
    }

    \caption[Contour plots assuming counterterms have a single power-law dependence on redshift]{We assess the impact of incorrectly assuming an \lcdm~ expansion history when fitting mock data generated from various dynamical dark energy models and assuming a single power-law redshift dependence for the counterterms. Left: Contour plots of the 2-loop EFTofLSS counterterms. Fitting to \lcdm\ mock data (red-dashed contours), \wowacdm\ DESI best fit (blue contours), \wowacdm\ model 1  (pink contours), \wowacdm\ model 2  (green contours).  Right: constraints on the cosmological parameter shifts ($\Delta X=X-X^{\rm fid}$), relative to the fiducial values used to generate the data. 
    }
    \label{fig:1pl_w0wa}
\end{figure*}

\begin{table*}
\centering
\begin{tabular}{lcccc}
\hline
Parameter & $\Lambda$CDM & $w_0w_a$ (DESI)  & $w_0w_a$ (model 1) & $w_0w_a$ (model 2) \\
\hline
\hline
$\Omega_m$ & $0.3158$ & $0.3114$& -&  - \\
\hline
$\Omega_b$ & $0.0494$ & -&  -&  -  \\
\hline
$h$ & $0.6732$ & $0.6751$&  -&  -\\
\hline
\noalign{\vskip 2pt} 
$\Ast \equiv 10^{9} A_{s}$ & $2.1005$ & -&  -&  -\\
\hline
$n_{\mathrm{s}}$ & $0.9660$ &  -&  -&  - \\
\hline
$w_0$ & $-1$ & $-0.838$ &-0.5&-1.2 \\
\hline
$w_a$ & $0$ & $-0.62$&-1&-0.5  \\
\hline
\end{tabular}
\caption{Cosmological parameters in the four mock data sets. }
\label{tab:mock-w0wa_cosmologies}
\end{table*}

For our validation tests, we generate mock matter power spectra at multiple redshifts for four different background cosmologies: a fiducial $\Lambda$CDM model and three $w_0w_a$CDM models with dynamical dark energy \citep{Linder:2002et, Chevallier:2000qy}. This setup allows us to investigate the impact of assuming an incorrect background expansion history when modeling the nonlinear matter power spectrum. In particular, we assess how fitting $w_0w_a$CDM mock data under a $\Lambda$CDM background assumption affects both the inferred EFT counterterms and the recovered cosmological parameters.

We consider four underlying cosmologies. The first is our fiducial $\Lambda$CDM model, while the remaining three assume a $w_0w_a$CDM background. One uses the DESI best-fit values \citep{DESI:2024hhd}, while the other two represent more extreme departures from $\Lambda$CDM in the $w_0-w_a$ plane and serve as stress tests. Their parameters are listed in Table~\ref{tab:mock-w0wa_cosmologies}. Parameters not explicitly varied are kept fixed to their fiducial $\Lambda$CDM values. In all cases, the inference model assumes a $\Lambda$CDM background. We can therefore assess how shifts in both the cosmological parameters and the EFT counterterms compensate for a misspecified description of the dark-energy evolution.

Fig.~\ref{fig:1pl_w0wa} shows the resulting posterior distributions, with the left panel comparing the inferred EFT counterterms. For the $\Lambda$CDM and DESI best-fit mocks, the posterior distributions are very similar, with only small shifts in a subset of parameters, indicating that the inferred counterterms are relatively insensitive to the modest change in the expansion history represented by the DESI best-fit $w_0w_a$CDM model.
Larger differences appear for the two more extreme $w_0w_a$CDM models. In these cases, several counterterm amplitudes and redshift-evolution parameters shift. This suggests that, when the assumed background expansion differs sufficiently from the true one, part of the resulting modification of the nonlinear matter power spectrum can be compensated by changes in the EFT counterterms. The counterterms therefore show a mild dependence on the assumed dark-energy evolution; however, the posterior distributions for the different cosmologies still overlap substantially.

The right panel of Fig.~\ref{fig:1pl_w0wa} shows the corresponding shifts in the inferred cosmological parameters relative to their fiducial values. As expected, the $\Lambda$CDM and DESI best-fit mocks yield broadly similar constraints. The more extreme $w_0w_a$CDM models, however, produce more visible shifts in the recovered cosmological parameters. The largest effect is seen in $A_s$, particularly for model 2, where the marginal posterior is noticeably displaced from the fiducial value. Smaller correlated shifts are also present in parameters such as $\Omega_m$, $n_s$, and $h$.

These shifts illustrate degeneracies: when a $w_0w_a$CDM power spectrum is analyzed assuming a $\Lambda$CDM background, the mismatch is not absorbed exclusively by the EFT counterterms. Instead, it is distributed between the EFT sector and the cosmological parameters. Indeed, the power spectrum modification in these models should also affect linear scales, which are not sensitive to the counterterms. Nevertheless, within the range of $w_0$ and $w_a$ explored here, the resulting shifts remain modest compared with the overall posterior widths, with the strongest response occurring for the more extreme dark-energy models.

Overall, we find that the inferred EFT counterterms depend only mildly on the background dark-energy evolution for cosmologies close to \lcdm.

\subsubsection{Baryonic feedback}
\label{sec:baryonic_mocks_pk}

\begin{figure*}[!t]

    \subfloat[Counterterms]{
        \includegraphics[width=0.48\textwidth]{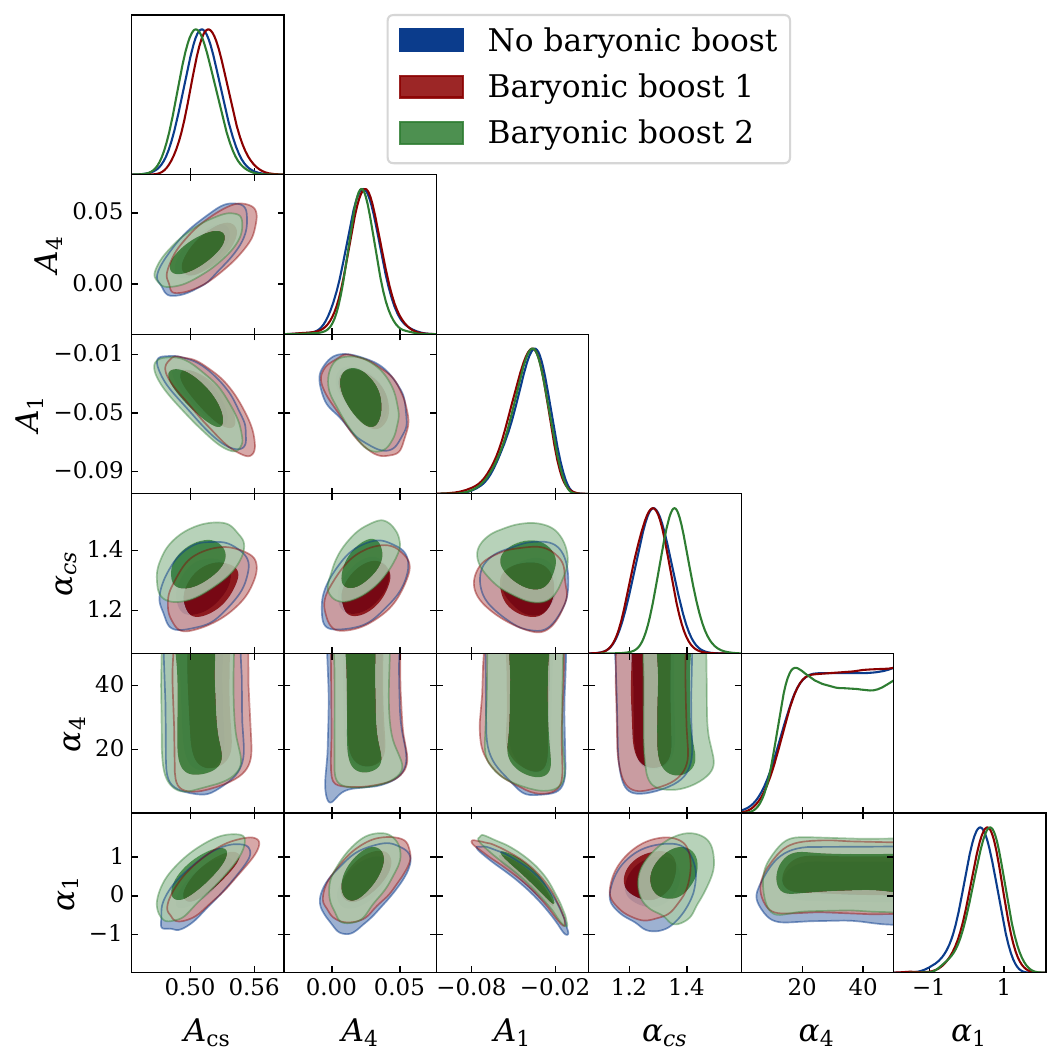}
        % \label{fig:cosmo_1pl}
    }
    \hfill
    \subfloat[Cosmological parameters]{
        \includegraphics[width=0.48\textwidth]{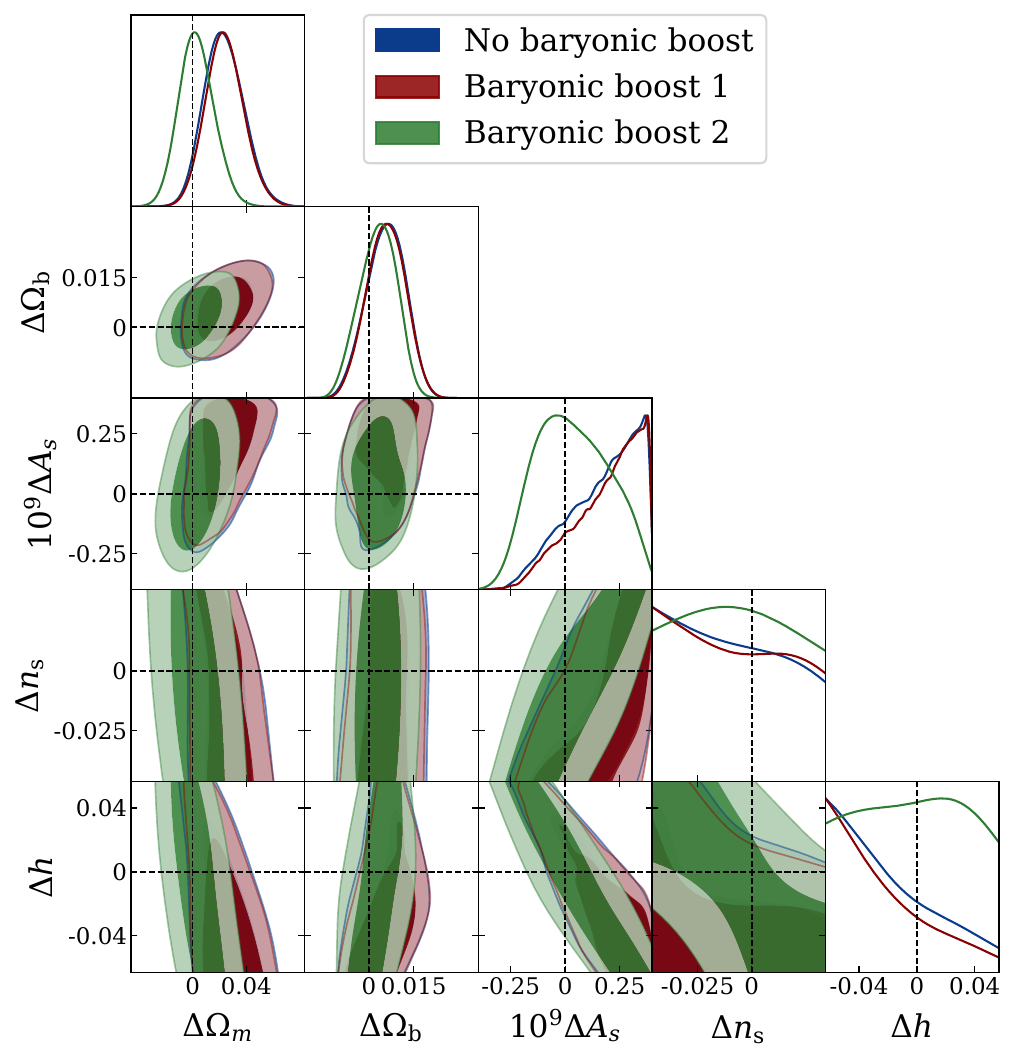}
        
    }

    \caption[Contour plots assuming counterterms have a \textbf{single power-law} dependence on redshift.]{Posterior distributions from the matter power spectrum mocks with no baryonic feedback (blue), BACCO Boost 1 (red), and BACCO Boost 2 (green). Left: constraints on the six EFT counterterm parameters. Right: constraints on the cosmological parameter shifts ($\Delta X=X-X^{\rm fid}$), relative to the fiducial values used to generate the data. The same background cosmology is used to generate all three mocks, so differences between the posterior distributions isolate the impact of the assumed baryonic feedback model.}
    \label{fig:1pl_baryonic_feedback}
\end{figure*}

\begin{figure*}
    \centering
    \includegraphics[width=\linewidth]{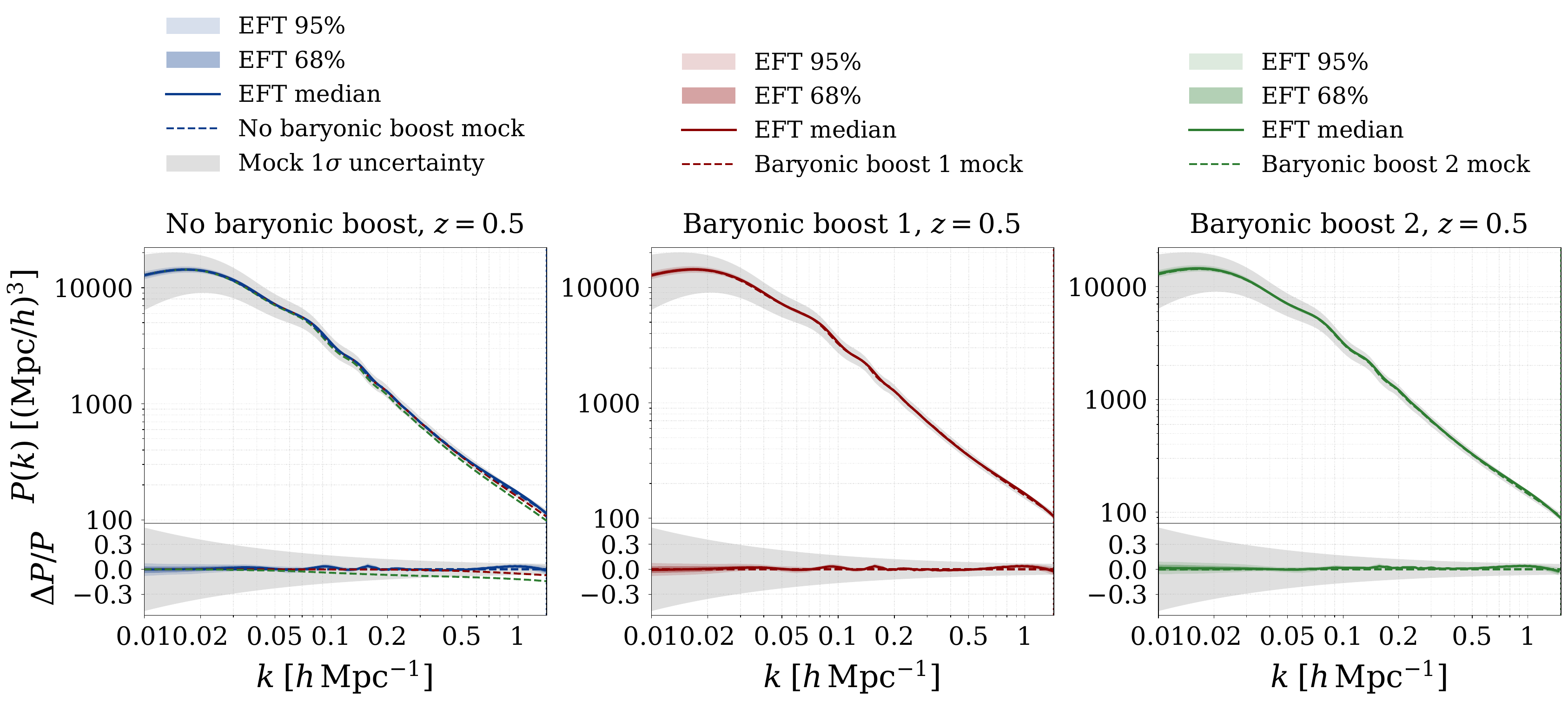}
    \caption[Power spectrum plots]{ Two-loop EFTofLSS fits to the matter power spectrum mocks with no baryonic feedback (left), BACCO Boost 1 (middle), and BACCO Boost 2 (right), at redshift $z=0.5$. Solid curves show the median EFT predictions, with shaded regions indicating the $68\%$ and $95\%$ posterior intervals. The lower panels show the fractional residuals relative to the true baryonic feedback model used for generating the mock spectra. }
    \label{fig:1pl_baryonic_feedback_pk}
\end{figure*}

\begin{table}
\centering
\begin{tabular}{lcc}
\hline
Parameter & Boost 1 & Boost 2\\
\hline
$\log_{10} M_c$ & 14.0 & 15.0 \\
$\log_{10}\eta$ & -0.30 & 0.69 \\
$\log_{10}\beta$ & -0.22 & -0.22 \\
$\log_{10}M_{1,z=0}^{\rm cen}$ & 10.5 & 10.5 \\
$\log_{10}\theta_{\rm out}$ & 0.25 & 0.47 \\
$\log_{10}\theta_{\rm inn}$ & -0.86 & -0.86 \\
$\log_{10}M_{\rm inn}$ & 13.4 & 13.5 \\
\hline
\end{tabular}
\caption{BACCO baryonic feedback models used in this work. The first model corresponds to the fiducial feedback calibration, while the second represents a stronger feedback scenario.}
\label{tab:bacco_feedback}
\end{table}

 In the previous section, we considered mock data without
 baryonic feedback. We now investigate how the inferred EFT counterterms respond to baryonic modifications of the nonlinear matter power spectrum in the presence of degeneracies with cosmological parameters. We apply the BACCO baryonic correction \citep{Arico:2020lhq} and restrict the analysis to the emulator's redshift range $0\leq z\leq1.5$.
We consider two representative BACCO feedback models, characterized by the parameters listed in Table~\ref{tab:bacco_feedback}, which control the efficiency and spatial distribution of baryonic feedback. The first corresponds to the fiducial BACCO calibration, while the second represents a stronger feedback scenario. All mock data sets are generated using the fiducial $\Lambda$CDM cosmology given in Table~\ref{tab:mock-w0wa_cosmologies}, allowing us to isolate the impact of baryonic feedback on the inferred parameters.

Figure~\ref{fig:1pl_baryonic_feedback} presents the MCMC constraints from five linearly spaced redshift snapshots. The left panel shows the posterior distributions of the EFT counterterm parameters. The no-feedback case and BACCO Boost 1 lead to broadly similar constraints, although small shifts are visible in several parameters. In contrast, the BACCO Boost 2 produces a more pronounced displacement of the posterior distributions, affecting both the counterterm amplitudes and their redshift evolution. The largest difference is observed in the redshift dependence of the sound-speed counterterm, $a_{\rm cs}$, indicating that the EFT parameters respond systematically to stronger baryonic modifications of the nonlinear matter power spectrum.

The right panel of Fig.~\ref{fig:1pl_baryonic_feedback} shows the corresponding constraints on the shifts of the cosmological parameters relative to their fiducial values. The fiducial cosmology remains broadly consistent with the inferred constraints in all three cases, although the stronger feedback model leads to visible shifts in some parameters. The posterior contours are also noticeably broader than those obtained in Fig.~\ref{fig:1pl_w0wa}. This degradation is expected for two main reasons. First, the present analysis includes only five redshift snapshots, reducing the available redshift information. Second, the analysis is restricted to $z\leq1.5$, where the range of Fourier modes that remain in the quasi-linear regime is more limited, weakening the cosmological constraints.
We find that $\Omega_m$ is biased by $1.5 \sigma$ in the No baryonic boost case and the Baryonic boost 1 case, which correspond to a low $\log_{10}\eta$ parameter. In contrast, for the stronger Baryonic boost 2 with a higher $\log_{10}\eta$, the result is less biased; this may reflect the specific counterterm parametrization chosen here. We discuss this further in Appendix \ref{sec:baryonic_mocks}, where we find that, for this analysis, our results remain unbiased when we account for the uncertainties in current weak lensing surveys.

Figure~\ref{fig:1pl_baryonic_feedback_pk} shows the corresponding two-loop EFTofLSS fits to the three matter power spectrum mock data sets. The top, middle, and bottom columns correspond to the no-feedback, BACCO Boost 1, and BACCO Boost 2 cases, respectively, for fixed redshift $z=0.5$. In each panel, the solid curve denotes the median EFT prediction, while the shaded regions indicate the $68\%$ and $95\%$ posterior intervals. The grey bands show these adopted uncertainties, and the lower subpanels show the fractional residuals relative to the corresponding mock spectrum.
For the no-feedback mock, the EFT prediction closely follows the input spectrum throughout most of the fitted range. The upper row also shows the two baryonic mock spectra, illustrating directly how the BACCO feedback models modify the matter power spectrum relative to the no-feedback case, with modest modifications for Boost 1 and considerably stronger for Boost 2, particularly towards smaller scales.
We find that the reconstructed \symeft spectrum follows the baryon-modified matter power spectrum reasonably well over most of the fitted range.

These results demonstrate that the EFT counterterms can absorb part of the modification induced by baryonic feedback in the mildly nonlinear regime. This is expected, since the counterterms encode the impact of unresolved short-scale physics on larger scales. However, a finite set of EFT operators with a prescribed redshift dependence is not guaranteed to reproduce an arbitrary baryonic modification exactly. In particular, the assumed power-law evolution of the counterterms may limit their ability to simultaneously capture the scale and redshift dependence introduced by strong feedback.

In addition, we calibrated the $k_{\rm fail}$ prescription used in this analysis without baryonic feedback. Its validity in the presence of strong baryonic modifications may therefore require further investigation, since baryonic physics may affect the scale at which the EFT description ceases to represent the nonlinear power spectrum accurately. Nevertheless, within the setup and scale range considered here, the EFT counterterms can partially accommodate baryonic modifications while retaining broadly consistent cosmological constraints.

\subsubsection{Sensitivity to \tpdf{$\ell_{\rm max}$}}

\begin{figure*}[!htbp]

    \subfloat[Cosmological parameters]{
        \includegraphics[width=0.48\textwidth]{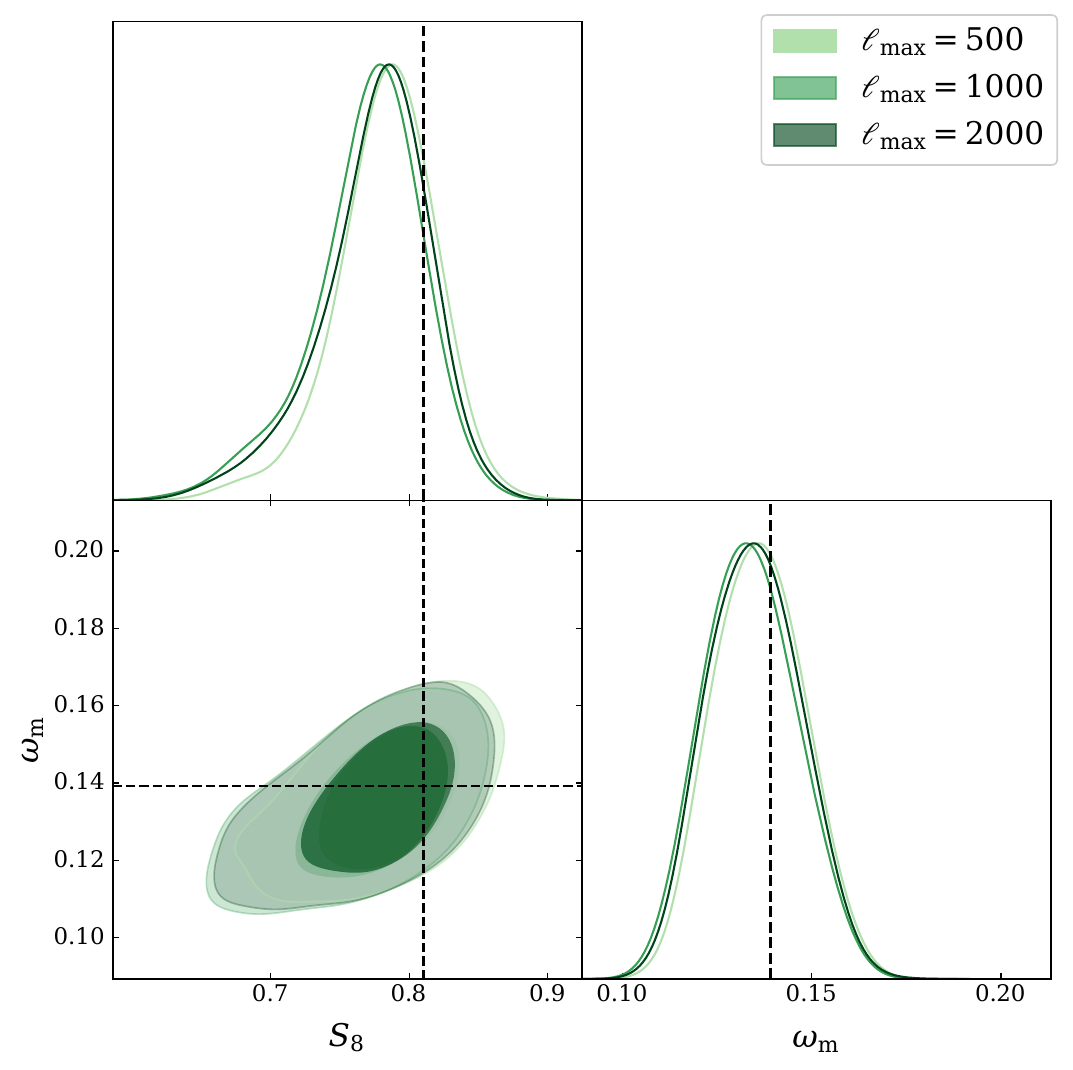}
        \label{fig:baryons_S8_omega_m_lmax}
    }
    \hfill
    \subfloat[Counterterms]{
        \includegraphics[width=0.48\textwidth]{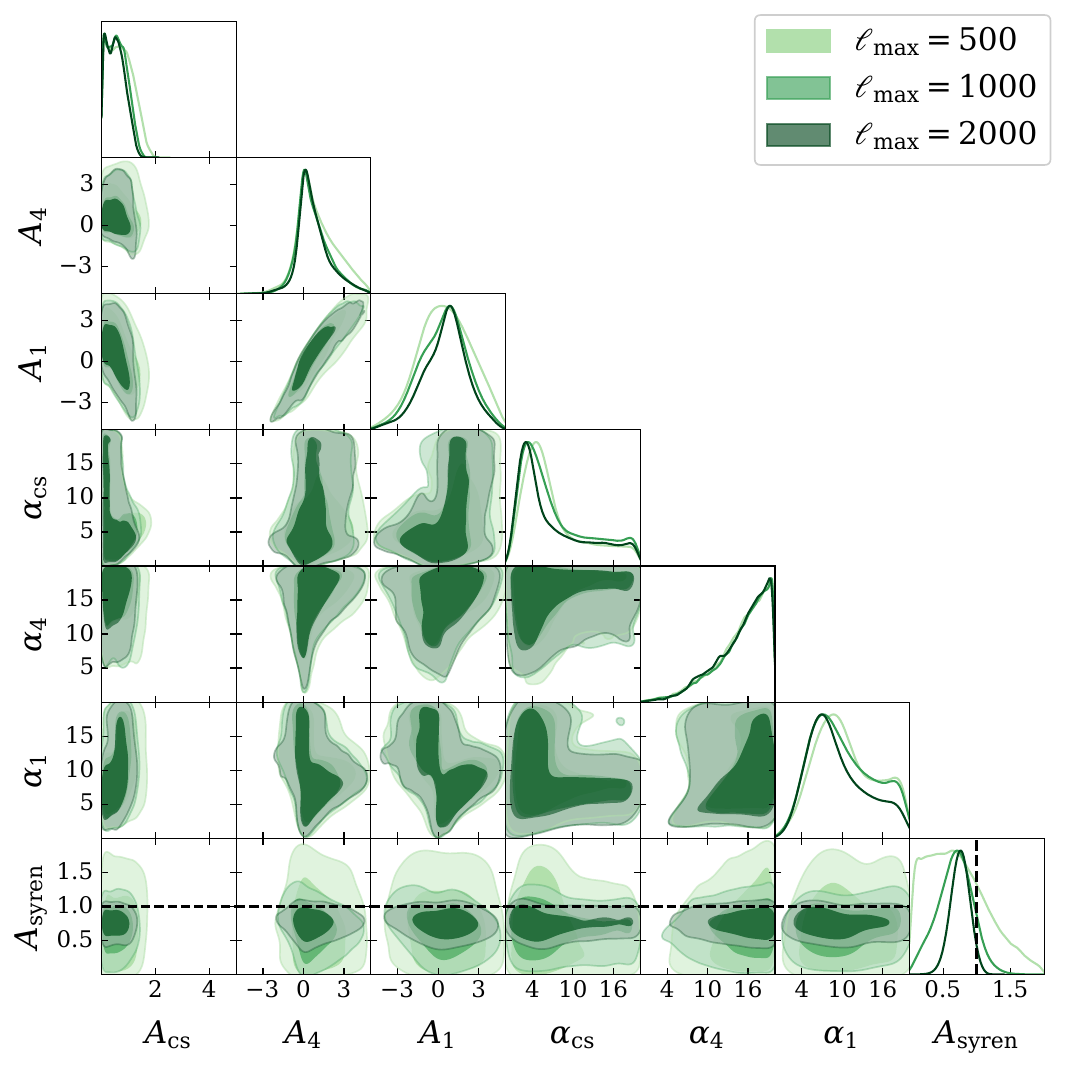}
        
    }

    \caption[Posterior distributions of the cosmological parameters using mock data.]{\textit{DES Y3 mock data.} Posterior distributions obtained from the noiseless DES Y3 mock analysis for different maximum multipoles, with baryonic boost 2. Left: cosmological constraints in the $S_8$--$\omega_m$ plane. Right: posterior distributions of the EFTofLSS parameters and $A_{\rm syren}$. The light, medium, and dark green contours correspond to $\ell_{\max}=500$, $1000$, and $2000$, respectively. The dashed lines in the left panel indicate the input mock cosmology. }
    \label{fig:des_mock_lmax}
\end{figure*}

We next investigate how sensitive the weak-lensing constraints are to the maximum multipole included in the analysis. We focus on $S_8$ and $\omega_m$, since these combinations are more directly constrained by cosmic shear than the individual parameters $A_s$, $h$, and $n_s$. We compute the theoretical angular power spectra using the same implementation of \symeft described in the previous subsection to evaluate the nonlinear matter power spectrum; see flow chart \ref{fig:class_symEFT_pipeline}. These spectra are subsequently projected into tomographic shear power spectra using CCL \citep{Chisari_2019}.

 Figure~\ref{fig:des_mock_lmax} compares the posterior distributions from the noiseless DES Y3 mock with BACCO Boost 2 as the analysis is progressively extended from $\ell_{\max}=500$ to $1000$ and $2000$.
The left panel shows the constraints in the $S_8$--$\omega_m$ plane. For all three scale cuts, the inferred cosmological parameters remain consistent with the input mock cosmology, although the preferred $S_8$ value shifts slightly. Including higher multipoles therefore primarily improves the precision of the cosmological constraints rather than substantially shifting the recovered cosmology.
The right panel shows the corresponding posterior distributions of the EFT counterterms and $A_{\rm syren}$. The counterterm posteriors remain broad and broadly stable as $\ell_{\max}$ is increased, with only modest changes in their shapes and preferred regions. This indicates that the additional high-$\ell$ information does not substantially improve EFT parameter determination.

In contrast, the constraint on the \syren amplitude, $A_{\rm syren}$, tightens progressively as $\ell_{\max}$ increases. This difference reflects the range of physical scales probed by the additional high-$\ell$ information. In our modeling, we use the EFT description only up to $k_{\rm fail}(z)$, while the \syren nonlinear prescription controls the matter power spectrum at smaller scales. Increasing $\ell_{\max}$ gives the cosmic-shear likelihood greater sensitivity to these higher-wavenumber modes and consequently increases its constraining power on $A_{\rm syren}$.

Overall, the stability of the EFT posteriors across the three scale cuts suggests that extending the analysis to higher multipoles primarily adds information about the nonlinear, high-$k$ contribution rather than significantly altering the inferred EFT counterterms.

We marginalize over small-scale uncertainties in the matter power spectrum using the $A_{\rm syren}$ parameter; an alternative approach, recently explored, is the inclusion of lensing-specific counterterms, as introduced in \cite{derose2026lensingcounternarrativeeffective} and subsequently implemented within a two-loop EFTofLSS framework in \citep{chen2026cosmicsheareffectivefield}. These terms provide additional freedom to account for short-scale contributions to projected weak-lensing observables that the matter power spectrum counterterms alone do not capture. Their inclusion may therefore improve the robustness of future analyses that seek to exploit increasingly small angular scales. This direction is also motivated by recent studies applying two-loop EFTofLSS calculations to galaxy weak-lensing surveys \citep{Saraivanov:2026sxc,2026arXiv260630713I}.

\section{Cosmological constraints with real data}
\label{sec:results}
We now apply the framework validated on mock data to current cosmological observations. We first consider CMB lensing by itself and in combination with primary CMB temperature and polarisation measurements. We then analyze DES Y3 cosmic shear, before combining the CMB and DES likelihoods to obtain joint constraints on the cosmological and EFT parameters.

\subsection{CMB Lensing + T\&E constraints}
We use CMB lensing measurements from the combined ACT DR6 \cite{ACT:2023kun,ACT:2023dou,ACT:2023ubw}, SPT-3G \cite{SPT-3G:2024atg}, and Planck NPIPE PR4 \cite{Carron:2022eyg} data sets through the publicly available joint lensing likelihood
\github{https://github.com/qujia7/spt_act_likelihood}\cite{SPT-3G:2025zuh}.
CMB lensing probes the integrated matter distribution between the last-scattering surface and the observer and is therefore sensitive to structure growth over a broad redshift range. Because part of the lensing signal comes from nonlinear scales, it provides a direct observational test of the two-loop EFTofLSS modeling adopted here.

We additionally include the Planck 2018 PR3 primary CMB temperature and polarisation likelihoods. Specifically, we use
\texttt{planck\_2018\_lowl.TT},
\texttt{planck\_2018\_lowl.EE}, and
\texttt{planck\_2018\_highl\_plik.TTTEEE\_lite},
as implemented in the publicly available Cobaya framework. These measurements tightly constrain the primordial spectrum and the background cosmological parameters and therefore help reduce cosmological degeneracies present in the lensing-only analysis.

\begin{figure*}[!htbp]

    \subfloat[Cosmological parameters]{
        \includegraphics[width=0.48\textwidth]{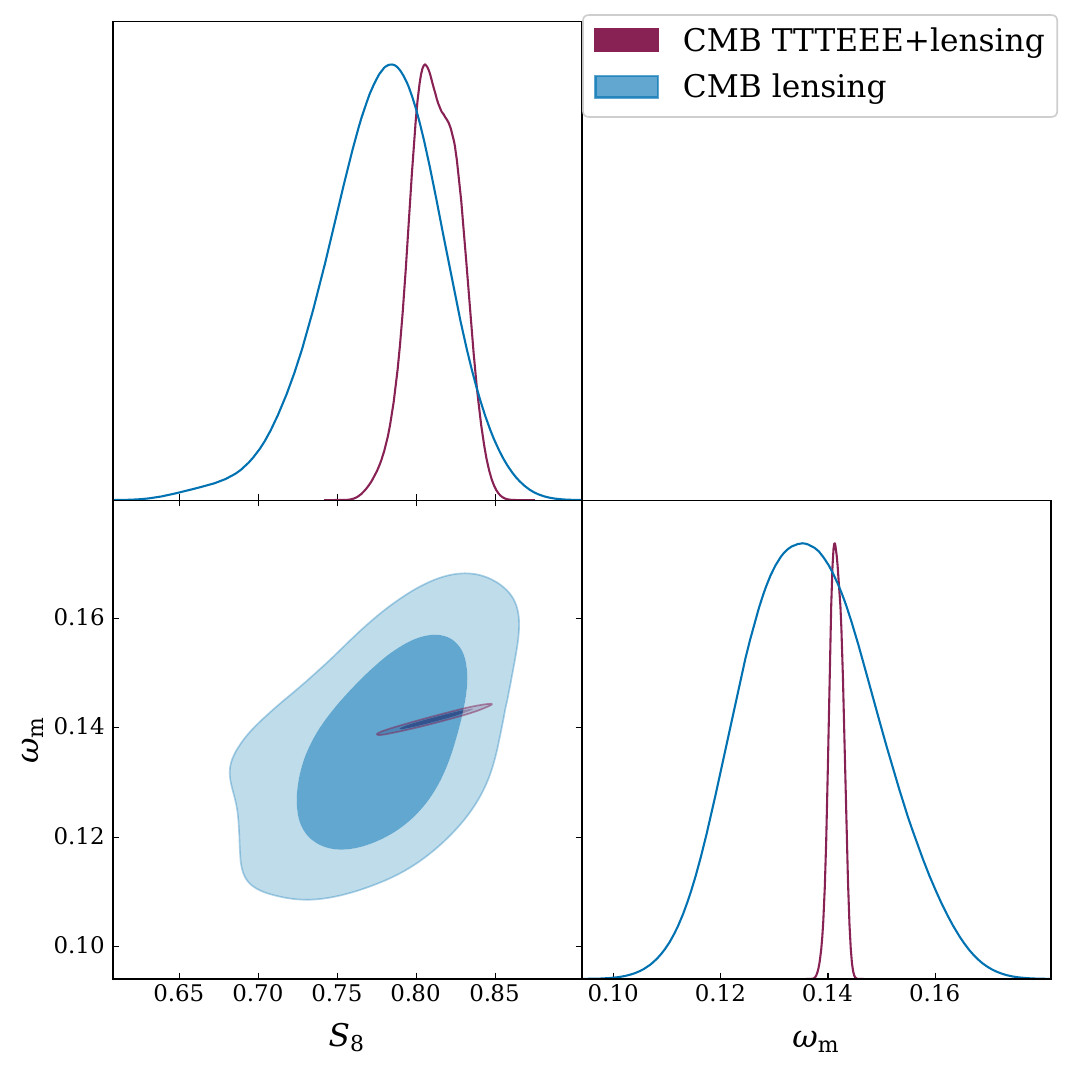}
        \label{fig:triangle_S8_omega_m_all-vs-lens}
    }
    \hfill
    \subfloat[Counterterms]{
        \includegraphics[width=0.48\textwidth]{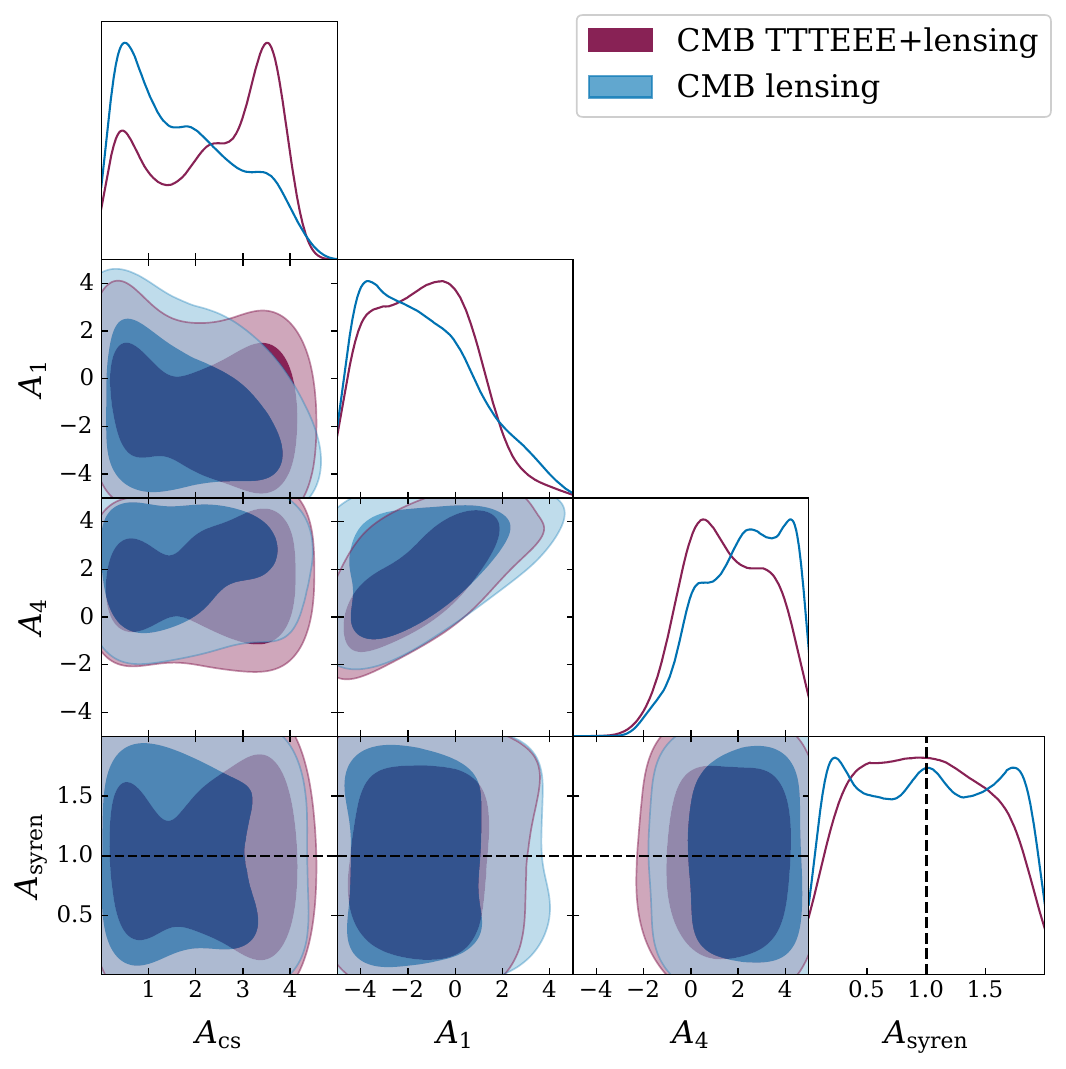}
        
    }

    \caption[Posterior distributions of the cosmological parameters (left) and EFTofLSS counterterms (right) obtained from the combination of CMB lensing and the Planck 2018 TT, TE, and EE likelihoods]{\textit{CMB TTTEEE+lensing data.} CMB constraints on the cosmological and EFT parameters. Left: posterior distributions of $S_8$ and $\omega_m$. Right: posterior distributions of three of the EFTofLSS parameters and $A_{\rm syren}$. Purple contours show the combination of CMB lensing with the Planck 2018 TT, TE, and EE likelihoods, while blue contours show CMB lensing alone.  }
    \label{fig:TTTEEE_pp_contour_ct}
\end{figure*}

The resulting posterior distributions are shown in Fig.~\ref{fig:TTTEEE_pp_contour_ct}, where we vary all six EFT parameters,
$\{A_{c_s},A_1,A_4,\alpha_{c_s},\alpha_1,\alpha_4\}$, and cosmological parameters,
simultaneously. The blue contours correspond to CMB lensing alone, while the purple contours include both CMB lensing and the Planck primary CMB likelihoods.
The left panel of Fig.~\ref{fig:TTTEEE_pp_contour_ct} shows the constraints in the $S_8$--$\omega_m$ plane. CMB lensing alone provides relatively broad cosmological constraints, with a clear degeneracy between the two parameters. Adding the Planck temperature and polarisation information substantially reduces the allowed cosmological parameter space, as expected.

The right panel shows the posterior distributions of the three EFT counterterm amplitudes together with $A_{\rm syren}$, while all six EFT counterterm parameters are varied in the inference. In contrast to the cosmological parameters, the EFT sector remains only weakly constrained. The broad posterior distributions indicate substantial degeneracies between the amplitudes and the assumed redshift evolution of the counterterms. Adding the primary CMB likelihoods modifies some of the posterior shapes but does not lead to a comparable improvement in the EFT constraints. This is expected because the primary CMB predominantly constrains the early-Universe and background cosmological parameters. At the same time, the EFT counterterms describe the nonlinear late-time matter distribution to which CMB lensing is sensitive.
A recent paper has explored improving constraints on the EFT sector through CMB temperature, polarization, and lensing \cite{saraivanov2026onetwoloopeftoflsssimons}, with promising results for the Simons Observatory.

In the lensing analysis, we additionally vary the nuisance amplitude $A_{\rm syren}$, which rescales the \syren nonlinear contribution used for $k>k_{\rm fail}$. The fiducial value $A_{\rm syren}=1$ corresponds to the unmodified \syren prediction. Its broad posterior further indicates that current CMB lensing data have limited constraining power on detailed modeling of the highest-$k$ contribution when the EFT and cosmological parameters are varied simultaneously.

\subsection{DES Y3 cosmic shear constraints}

Although CMB lensing is sensitive to the nonlinear matter distribution (see Fig.~\ref{fig:1pl_Cl_phiphi_counterterms}), we showed in the previous section that current CMB lensing measurements provide only weak constraints on the full EFTofLSS counterterm sector. We therefore turn to cosmic shear measurements from the Dark Energy Survey Year 3 (DES Y3), following the methodology of Ref.~\citep{Garc_a_Garc_a_2024}.
Compared with CMB lensing, DES cosmic shear is more strongly weighted towards lower redshifts, where nonlinear structure formation plays a larger role. It therefore provides a complementary probe of the EFT counterterms and of the transition between the perturbative and nonlinear regimes. This also makes DES particularly useful for assessing the sensitivity of the inferred cosmological parameters to the treatment of small scales.

The Dark Energy Survey (DES) is a photometric survey covering approximately \(5000~\mathrm{deg}^2\) of the southern sky, with observations of more than 300 million galaxies. In this work, we use the Year 3 (DES Y3) weak-lensing data, which are divided into four tomographic redshift bins. Each bin has a source-galaxy redshift distribution, with the highest-redshift bin extending to approximately \(z\simeq1.7\).

\begin{figure*}[!htbp]

    \subfloat[Cosmological parameters]{
        \includegraphics[width=0.45\textwidth]{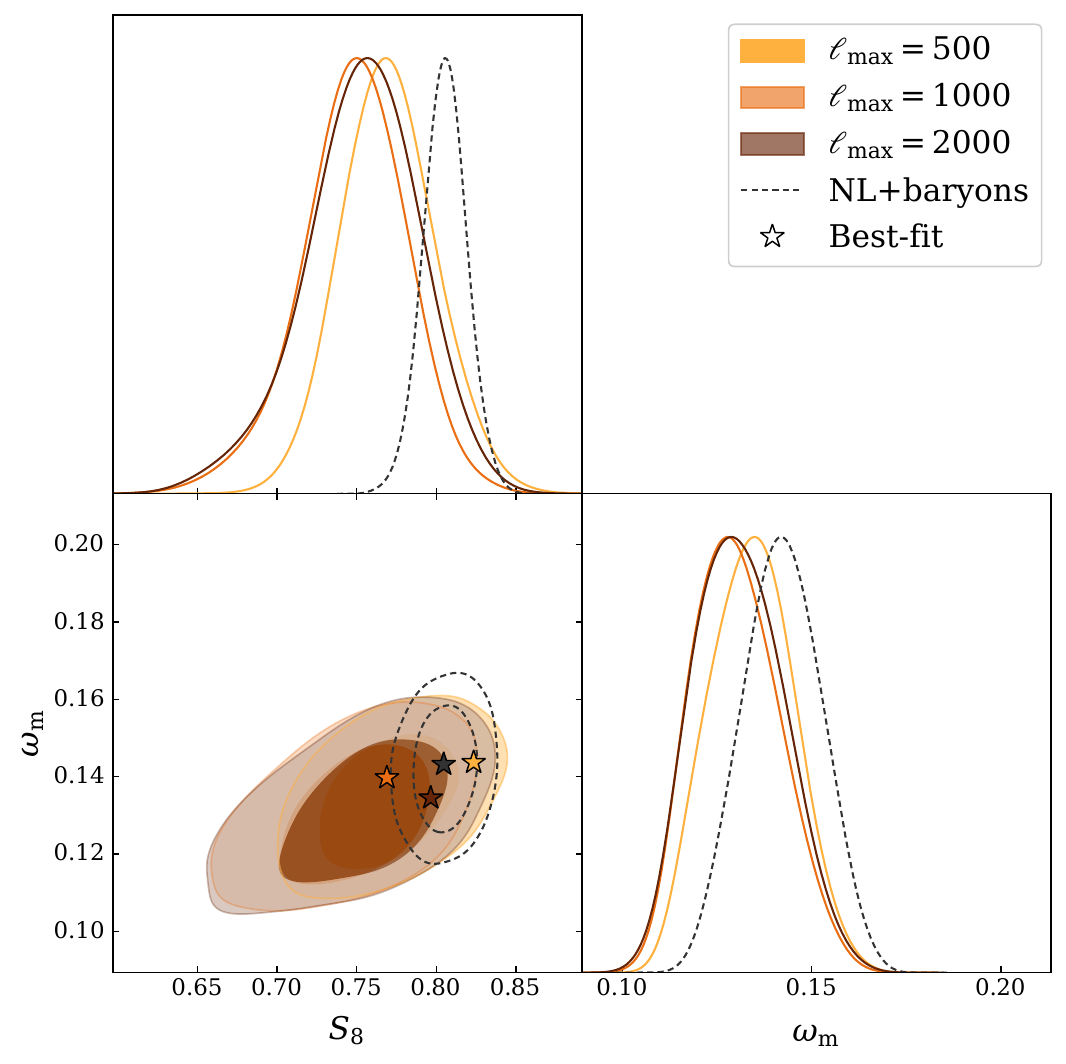}
        % \label{fig:cosmo_1pl}
    }
    \hfill
    \subfloat[Counterterms]{
        \includegraphics[width=0.45\textwidth]{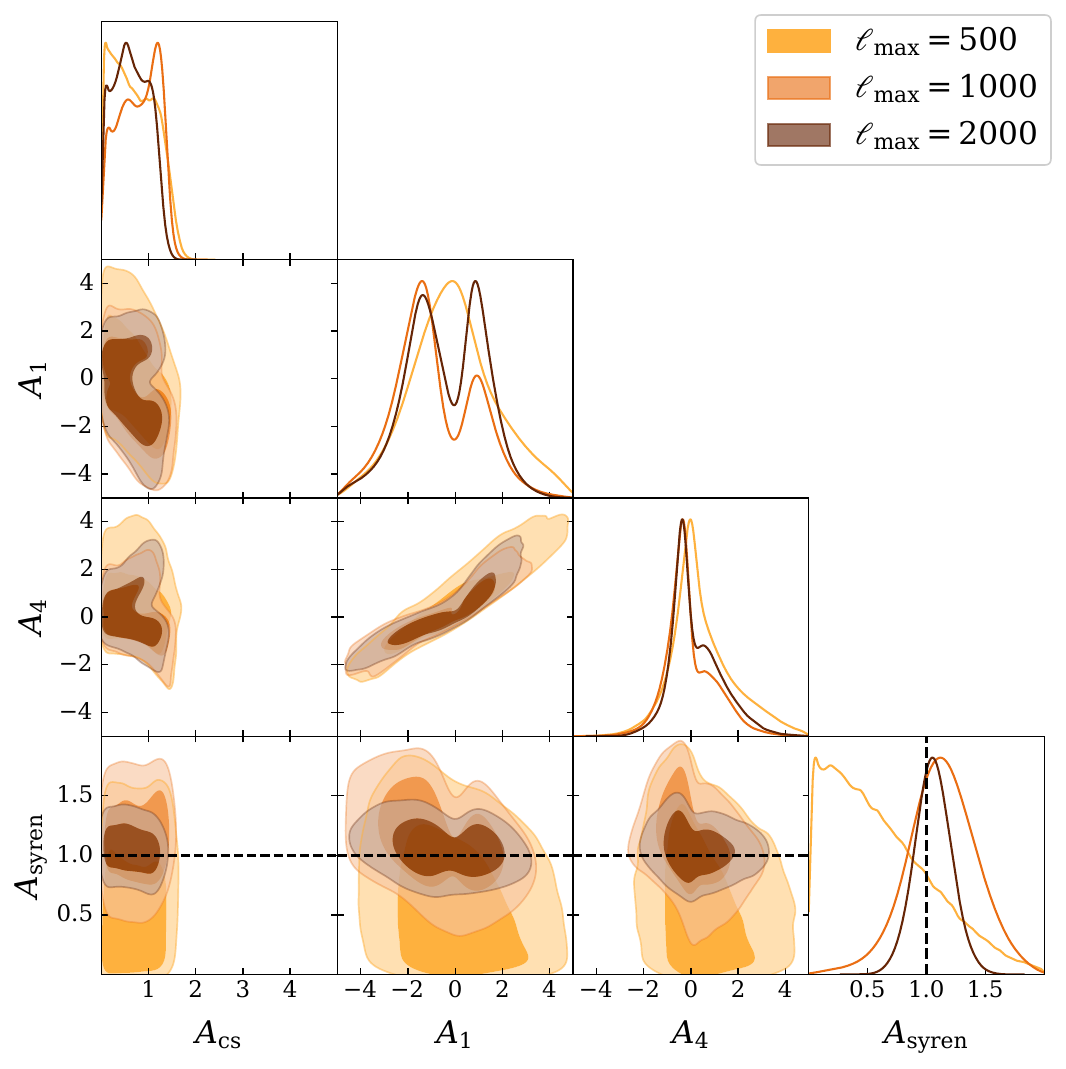}
        
    }

    \caption[Posterior distributions obtained from mock DES Y3 cosmic shear data.]{\textit{DES Y3 data.} Posterior distributions obtained from the DES Y3 cosmic-shear analysis for different maximum multipoles. Left: constraints on $S_8$ and $\omega_m$. Right: constraints on three of the  EFTofLSS parameters and $A_{\rm syren}$. The light, medium, and dark orange contours correspond to $\ell_{\max}=500$, $1000$, and $2000$, respectively. The additional ``NL+baryons'' contour shows the reference analysis using the nonlinear matter power spectrum model together with the adopted baryonic correction. The dashed line at $A_{\rm syren}=1$ indicates the unmodified \syren prediction. The star markers indicate the best-fit cosmological parameters for the corresponding analyses.}
    \label{fig:des_ct}
\end{figure*}

We apply the analysis to the observed DES Y3 cosmic-shear data and investigate how sensitive the constraints are to the maximum multipole included in the likelihood. Figure~\ref{fig:des_ct} shows the posterior distributions obtained for $\ell_{\max}=500$, $1000$, and $2000$.

The left panel of Fig.~\ref{fig:des_ct} shows the constraints in the $S_8$--$\omega_m$ plane for $\ell_{\max}=500$, $1000$, and $2000$. The posterior distributions remain relatively stable as the maximum multipole increases, with substantial overlap among the three scale cuts. Extending the analysis to higher multipoles produces only modest shifts in the preferred cosmological parameters. This behavior is consistent with the mock-data tests, which also showed a stable recovery of the cosmology across different choices of $\ell_{\max}$.

A more noticeable difference appears when comparing the EFT+Syren constraints with the reference analysis based on the full nonlinear matter power spectrum together with the adopted baryonic correction (dashed unfilled contours). 
The best-fit cosmological parameters inferred using the two-loop EFTofLSS model agree well with those obtained from the NL+baryons prescription. However, the marginalized EFTofLSS contours are noticeably broader, indicating weaker constraints on the cosmological parameters. This broadening likely reflects the additional freedom introduced by the six EFT counterterm parameters and $A_{\rm syren}$, which generate degeneracies with the cosmological parameters. Marginalization over these additional directions in parameter space may also introduce volume effects, contributing to the differences between the marginalized posterior distributions and the best-fit values.

The right panel shows the posterior distributions of the EFT counterterm amplitudes, $A_{c_s}$, $A_1$, and $A_4$, together with $A_{\rm syren}$, while the inference varies the redshift-evolution parameters simultaneously. The EFT amplitudes remain broad and largely stable across the three scale cuts, with only modest changes in their posterior distributions. We notice that $A_{cs}$ is consistently bounded above at $A_{cs} \lesssim 2$, as larger values lead to a poor fit to the data.
The constraint on $A_{\rm syren}$ becomes more informative as we include higher multipoles. This behavior reflects the cosmic-shear signal's increased sensitivity to smaller physical scales. Increasing $\ell_{\max}$ therefore increases the relative sensitivity of the likelihood to the high-$k$ contribution and consequently to $A_{\rm syren}$.

\subsection{Joint CMB and DES Y3 constraints}
\begin{figure*}[!htbp]

    \subfloat[Cosmological parameters]{
        \includegraphics[width=0.45\textwidth]{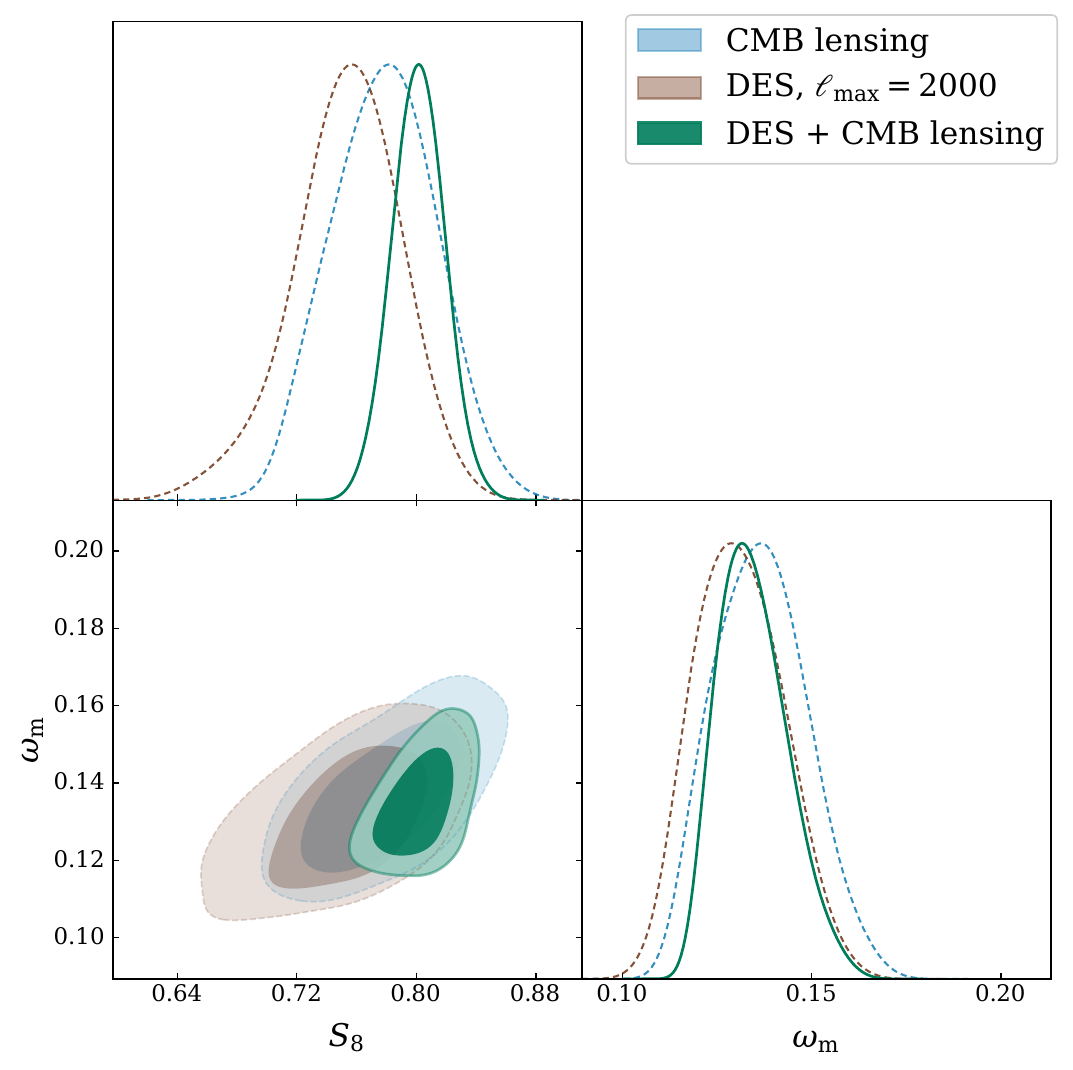}
        % \label{fig:cosmo_1pl}
    }
    \hfill
    \subfloat[Counterterms]{
        \includegraphics[width=0.45\textwidth]{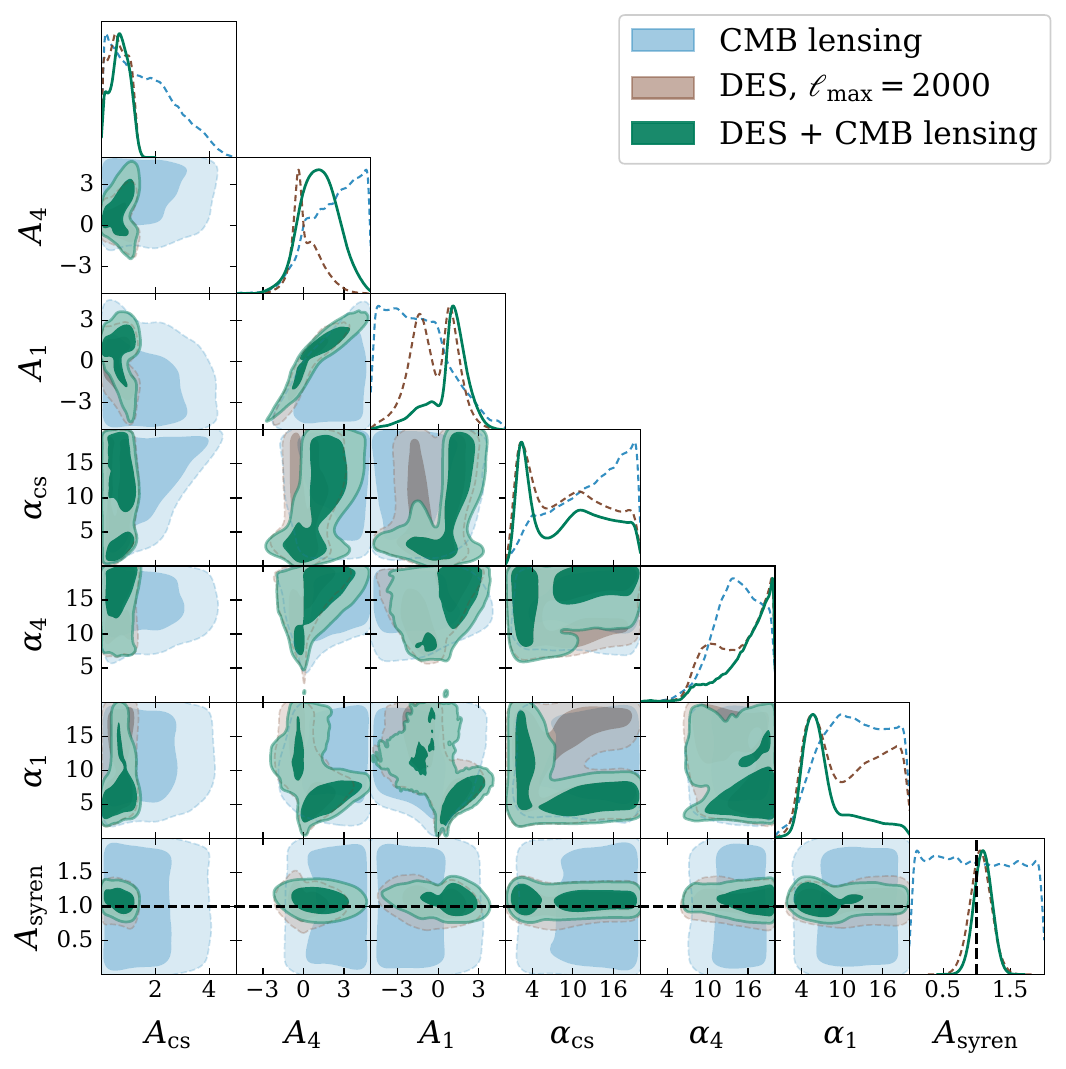}
        
    }\\
    \subfloat[Cosmological parameters]{
        \includegraphics[width=0.45\textwidth]{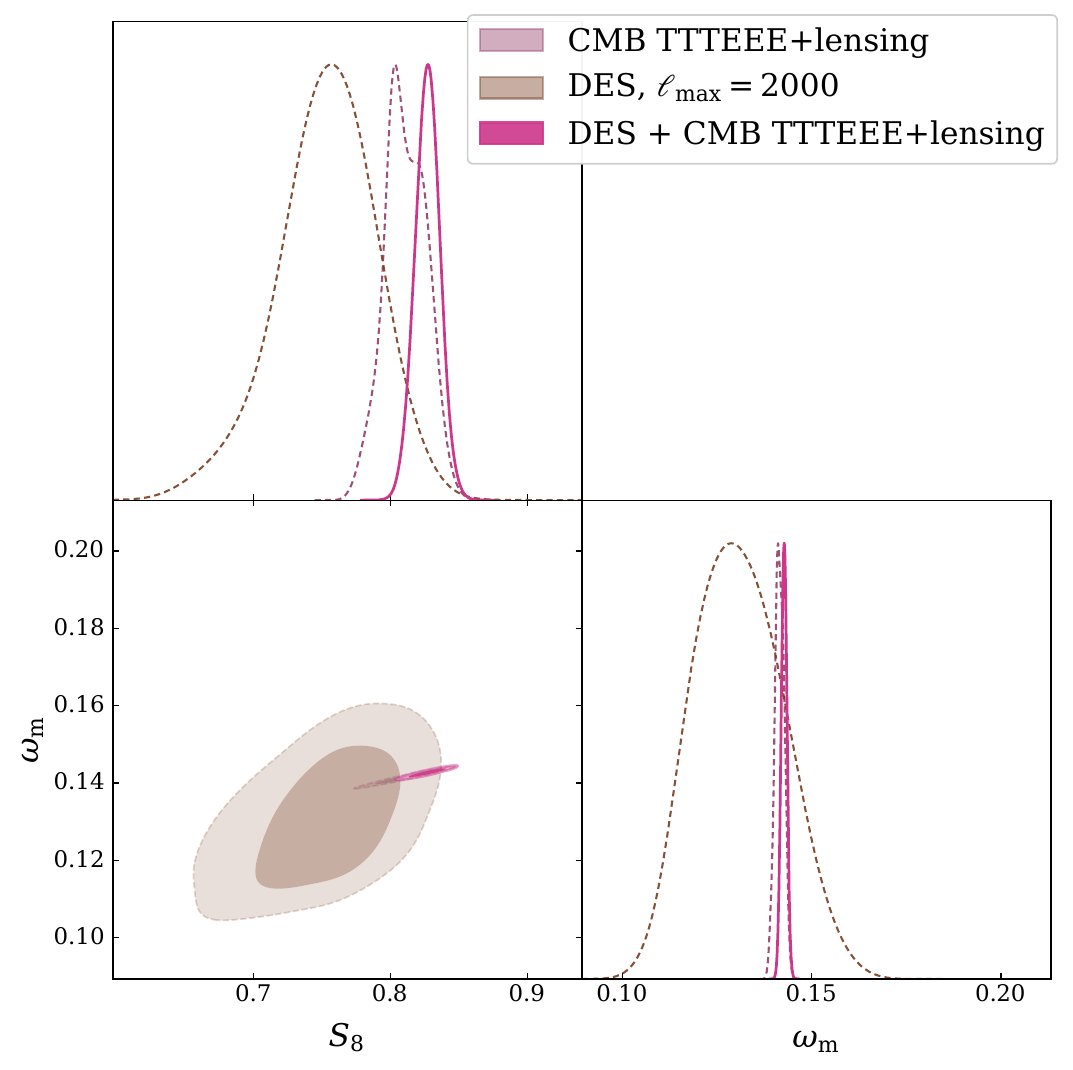}
        \label{fig:triangle_S8_omega_m_all}
    }
    \hfill
    \subfloat[Counterterms]{
        \includegraphics[width=0.45\textwidth]{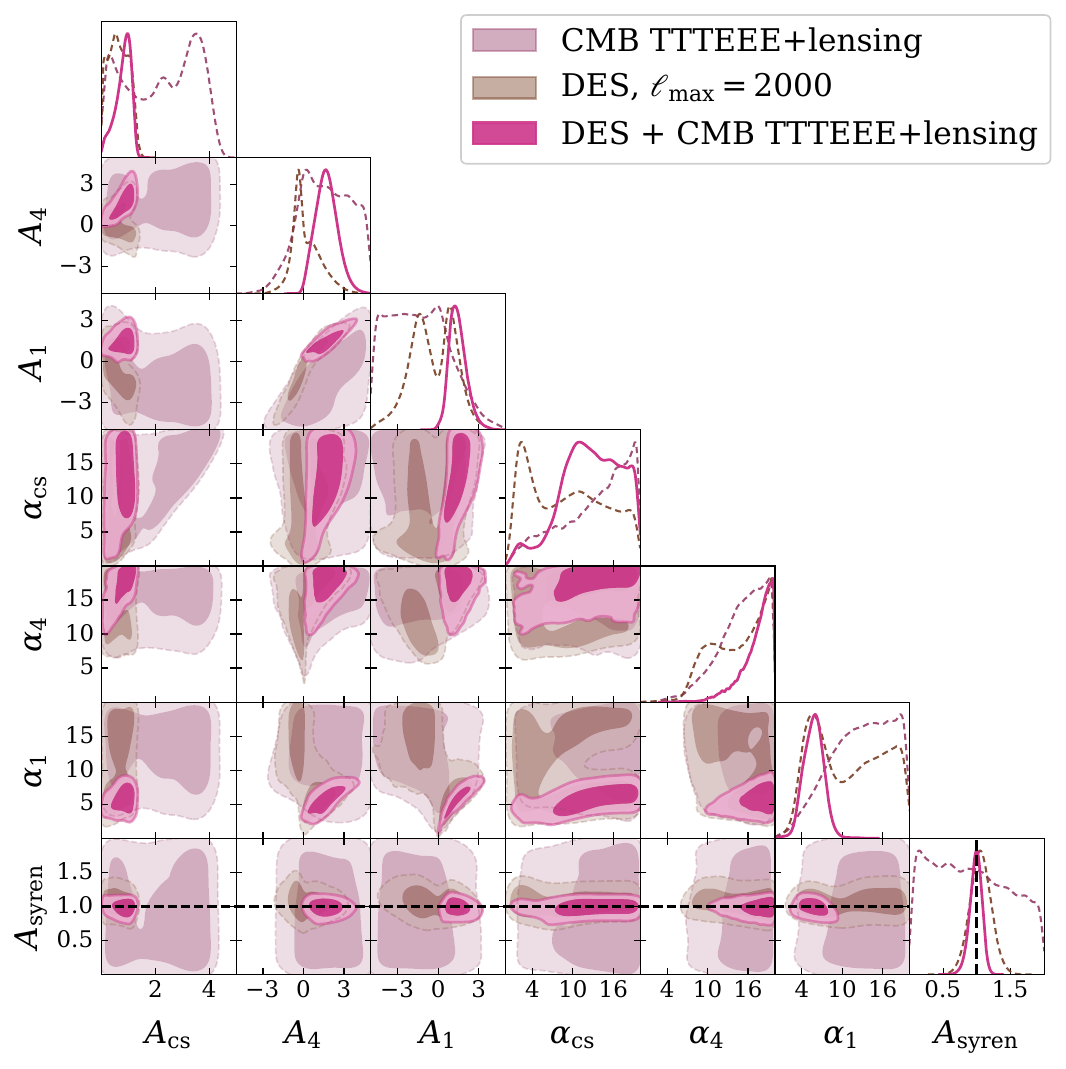}
        
    }

    \caption[Posterior distributions of the cosmological parameters using combined data sets.]{\textit{DES Y3+ CMB.} 
    Top row shows the posterior distributions from CMB+lensing, DES Y3 cosmic shear, and their combination. Left: cosmological constraints in the $S_8$--$\omega_m$ plane. Right: constraints on the six EFTofLSS counterterm parameters and $A_{\rm syren}$. Dashed light blue contours show CMB+lensing alone, dashed light brown contours DES Y3 with $\ell_{\max}=2000$, and solid green contours the joint DES Y3+CMB-lensing analysis. 
    Bottom row shows the posterior distributions from CMB TTTEEE+lensing, DES Y3 cosmic shear, and their combination. Left: cosmological constraints in the $S_8$--$\omega_m$ plane. Right: constraints on the six EFTofLSS counterterm parameters and $A_{\rm syren}$. Dashed light purple contours show CMB TTTEEE+lensing alone, dashed light brown contours DES Y3 with $\ell_{\max}=2000$, and solid pink contours the joint DES Y3+CMB TTTEEE+lensing analysis. 
    }
    \label{fig:des_cmb_joint}
\end{figure*}

Lastly, we combine the DES Y3 cosmic-shear likelihood with the CMB data. Figure~\ref{fig:des_cmb_joint} shows two complementary combinations. The top row compares CMB lensing alone, DES Y3 with $\ell_{\max}=2000$, and their joint likelihood. The bottom row additionally includes the Planck 2018 primary CMB temperature and polarisation likelihoods, comparing CMB TTTEEE+lensing, DES Y3, and the full DES Y3+CMB TTTEEE+lensing combination.
 DES cosmic shear and CMB lensing probe the matter distribution over different, but overlapping, redshift ranges. DES is predominantly sensitive to lower-redshift structure, where nonlinear corrections are more important, whereas the CMB-lensing kernel extends to substantially higher redshifts, with their combination probing the nonlinear matter distribution over a broader range of cosmic time. This is particularly useful for the present analysis, since the EFT counterterms are described by both an amplitude and a redshift-dependent power law. 

The top-left panel of Fig.~\ref{fig:des_cmb_joint} shows that combining DES Y3 with CMB lensing reduces the allowed region in the $S_8$--$\omega_m$ plane relative to either lensing data set individually. The joint posterior lies in the overlap region between the two data sets for $\omega_m$ and at higher values for $S_8$, which might be a result of the multidimensionality of our analysis.
The corresponding EFT constraints are shown in the top-right panel of the same figure. The combined DES+CMB lensing contour reduces some of the parameter degeneracies by requiring a common set of EFT counterterms to simultaneously describe the matter distribution over this redshift range. Nevertheless, several of the counterterm parameters remain only weakly constrained.

The bottom row of Fig.~\ref{fig:des_cmb_joint} shows the effect of additionally including the Planck primary CMB likelihoods. As noted above, the temperature and polarization measurements strongly constrain the background cosmological parameters and the primordial fluctuation spectrum. Combining these constraints with DES Y3 therefore results in a substantially smaller allowed region in the $S_8$--$\omega_m$ plane. The DES data provide complementary information on the late-time clustering amplitude, while the primary CMB tightly constrains the underlying cosmology.
The full combination also improves the determination of the EFT sector relative to the individual analyses. In particular, the complementary redshift sensitivity of DES and CMB lensing helps reduce degeneracies between the counterterm amplitudes and their redshift evolution. The improvement is not uniform across all EFT parameters, and some remain relatively broad, but the joint likelihood provides the strongest constraints obtained in this work.
The counterterms' redshift evolution from this analysis is shown in Fig.~\ref{fig:c_z}.

The DES Y3-only posteriors also exhibit a bimodal structure in $A_1$, which is substantially reduced when CMB lensing is included. This may arise from degeneracies between the counterterm amplitudes and their redshift-evolution parameters, $\alpha_1$. Since CMB lensing probes a broader redshift range than cosmic shear, combining the two datasets provides additional sensitivity to the counterterm evolution, helping to distinguish between the two modes.

\section{Discussion}
\label{sec:discussion}

We have developed and validated an end-to-end two-loop EFTofLSS framework for modeling the nonlinear matter power spectrum and weak-lensing observables.
A key component of this framework is a symbolic emulator for the EFT breakdown scale, $k_{\rm fail}$. Allowing $k_{\rm fail}$ to depend on cosmology enables the analysis to retain the range of mildly nonlinear scales over which the two-loop EFT description remains accurate, while avoiding the overly conservative loss of information associated with adopting a single minimum value of $k_{\rm fail}$ across the full parameter space. In practice, this leads to a more stable and informative cosmological inference.
We implemented the symbolic expressions in both CLASS and the \symeft Python package \github{https://github.com/despf/symEFT}, allowing efficient evaluation of the two-loop nonlinear matter power spectrum within standard cosmological inference pipelines. The analytical form of the emulators makes their evaluation computationally inexpensive while retaining sufficient accuracy over the cosmological parameter range considered in this work.

We first investigated how the EFT counterterms depend on the assumed background cosmology using $\Lambda$CDM and $w_0w_a$CDM mock data. For cosmologies close to $\Lambda$CDM, including the DESI best-fit $w_0w_a$CDM model considered here, the inferred counterterms remain very similar to those obtained for the fiducial $\Lambda$CDM case. More visible shifts appear for the more extreme $w_0w_a$CDM models, indicating a mild dependence of both the counterterm amplitudes and their redshift evolution on the underlying dark-energy history. When the $w_0w_a$CDM mocks are analyzed assuming a $\Lambda$CDM background, the resulting mismatch is absorbed jointly by shifts in the EFT and cosmological parameters rather than by the counterterms alone. 

We also investigated the response of the EFT counterterms to baryonic feedback using the BACCO baryonic correction model. The inferred counterterms shift systematically as baryonic feedback strengthens, showing that the EFT sector has some freedom to accommodate baryon-induced modifications of the matter power spectrum in the mildly nonlinear regime. The stronger feedback model produces more pronounced shifts in both the counterterm amplitudes and their redshift evolution. However, the counterterms do not completely reproduce an arbitrary baryonic modification, and their ability to do so depends on the flexibility of the adopted EFT parametrization and on the range of scales included in the analysis. These results suggest that EFT counterterms can absorb part of the impact of unresolved baryonic physics, although a dedicated treatment of baryonic effects remains important for precision analyses.
The \symeft\ code used in this work is flexible enough to accommodate different choices for the redshift dependence of the counterterms with only minor modifications. This is because the symbolic emulators capture only the scale dependence of the loop integrals, while the redshift dependence is factorized out and specified independently.

Applying the framework to current CMB lensing measurements, we find that CMB lensing alone provides only weak constraints on the full six-dimensional EFT parameter space. The broad posterior distributions reflect substantial degeneracies between the counterterm amplitudes and their redshift evolution. Adding the Planck 2018 temperature and polarisation data does not significantly impact constraints on the EFT parameters, since the primary CMB is only indirectly sensitive to the late-time nonlinear corrections described by the counterterms.

The DES Y3 cosmic-shear analysis provides greater sensitivity to the nonlinear low-redshift matter distribution and consequently yields stronger constraints on the EFT amplitudes than CMB lensing alone. The redshift-evolution parameters remain comparatively weakly constrained, reflecting the limited ability of current data to determine the detailed time dependence of the counterterms. Increasing the maximum multipole from $\ell_{\max}=500$ to $2000$ produces only modest changes in the recovered cosmological parameters, with substantial overlap between the posterior distributions obtained for the different scale cuts. The EFT amplitudes are similarly stable, with most information from higher multipoles contributing to constraining the nonlinear nuisance parameter $A_{\rm syren}$. 
The two-loop EFTofLSS model yields best-fit cosmological parameters consistent with the reference NL+baryons analysis, but broader marginalized posteriors. This likely reflects the additional freedom introduced by the EFT counterterms and $A_{\rm syren}$, leading to parameter degeneracies and potentially Bayesian volume effects.

The combination of DES Y3 cosmic shear and CMB lensing provides complementary information on the nonlinear matter distribution over a broad redshift range. DES is weighted towards lower redshifts, where nonlinear corrections are more important, while the CMB-lensing kernel extends to substantially higher redshifts. Requiring a common set of EFT parameters to describe both observables helps reduce degeneracies between the counterterm amplitudes and their redshift evolution. Adding the Planck primary CMB likelihood further tightens the cosmological sector, yielding the strongest joint constraints in this work. The improvement in the EFT sector is not uniform across all parameters, but the combined analysis demonstrates the benefit of exploiting probes with complementary redshift sensitivity.

The results presented here demonstrate that symbolic emulation provides a practical route for incorporating two-loop EFTofLSS calculations into cosmological parameter inference. Current weak-lensing measurements are beginning to constrain the amplitudes of the EFT counterterms, while their detailed redshift evolution remains only weakly determined. Combining low- and high-redshift lensing observations improves the constraining power by probing the nonlinear matter distribution over a wider range of cosmic time. Further theoretical development of small-scale modeling, together with the increased statistical precision of upcoming surveys, will be essential to fully exploit the information contained in nonlinear large-scale structure.

\section{Acknowledgements}
The research leading to these results has received support from the European Structural and Investment Funds and the Czech Ministry of Education, Youth and Sports (project No. FORTE---CZ.02.01.01/00/22\_008/0004632). CS acknowledges support from the Royal Society Wolfson Visiting Fellowship ``Testing the properties of dark matter with new statistical tools and cosmological data''. During the preparation of this work, the authors used Claude (Anthropic) and ChatGPT (OpenAI) to assist with language editing, plotting scripts and debugging code. The authors reviewed these scripts and take full responsibility for the results presented here.

\section{Data availability}
The data  used for training and validation of the  $k_{\rm fail}$ emulator are publicly available in Zenodo; DOI: \url{https://doi.org/10.5281/zenodo.25017323}, as well as the MCMC chains of the combined likelihood analysis of Des Y3 and CMB TTTEEE+lensing.

\appendix

\section{SR and $k_{\rm fail}$ determination}
\label{k_fail}

In this section, we present a symbolic emulator for $k_{\text{fail}}$, which characterizes the scale at which the 2-loop EFTofLSS ceases to follow the full nonlinear matter power spectrum within 3\% error. 
We begin the optimization at $z=3$, the maximum redshift available in the \syren~ emulator. Because structure formation is less evolved at high redshift, the nonlinear corrections are smaller, and the EFT counterterms are expected to be closer to zero, providing a stable starting point for the optimization. The fitting then proceeds sequentially towards lower redshifts. At each redshift, the optimization is initialized within a small interval centered on the best-fit solution from the previous step. This strategy exploits the expected smooth evolution of the counterterms with redshift, improving convergence and preventing spurious discontinuities in the fitted functions.

\begin{figure}
    \centering
    \includegraphics[width=\linewidth]{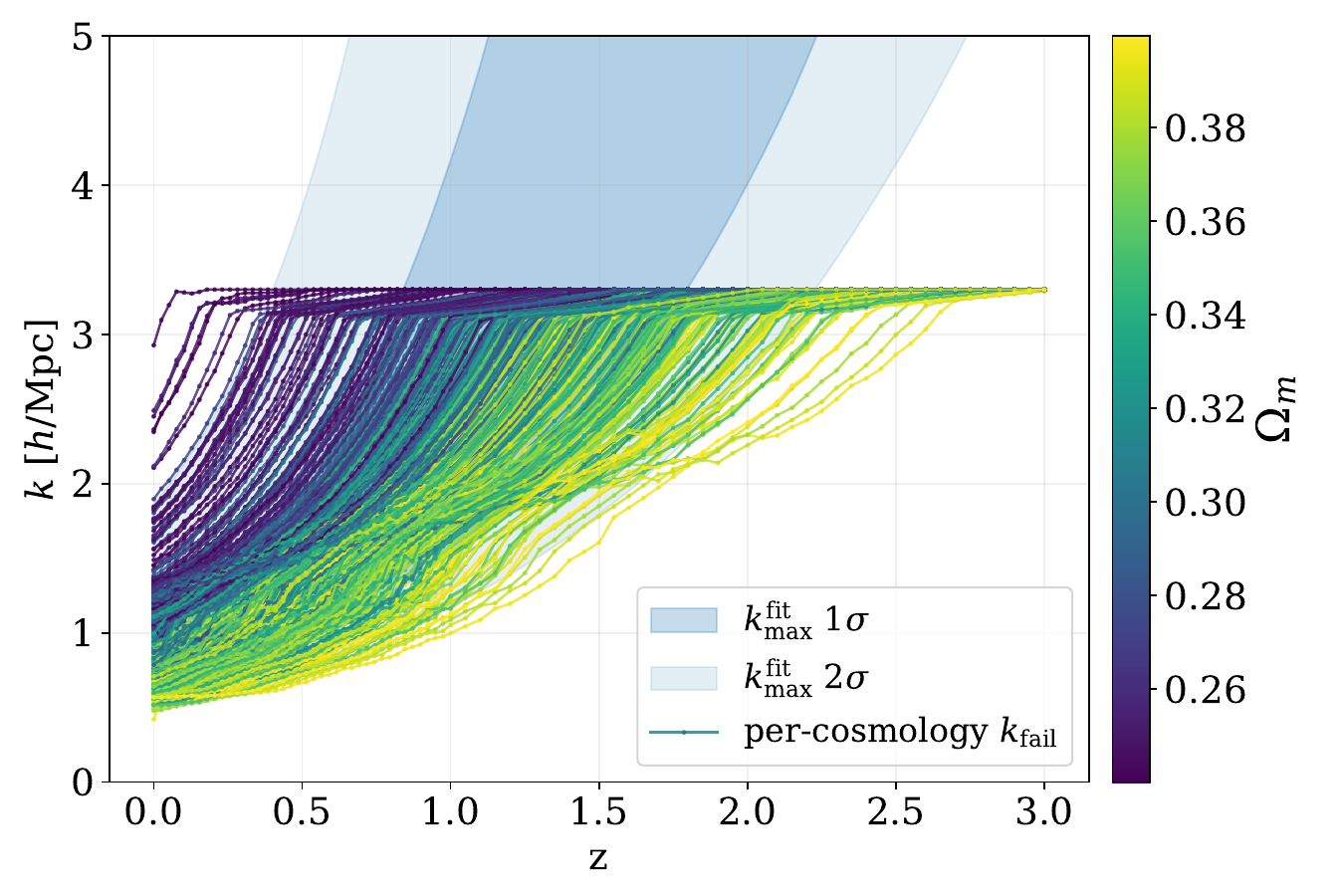}
    \caption[Plot of the estimated $k_{\rm fail}$ calculated by fitting 400 cosmologies.]{Plot of the estimated $k_{\rm fail}$ calculated by fitting 400 cosmologies. In the color bar, we show $\Omega_m$; each line corresponds to one set of cosmological parameters. With blue, we show the one- and two-$\sigma$ deviations from the mean of $3 k_{\rm NL}$, the nonlinear scale.}
    \label{fig:kfail_vs_z}
\end{figure}
\begin{figure}
    \centering
    \includegraphics[width=\linewidth]{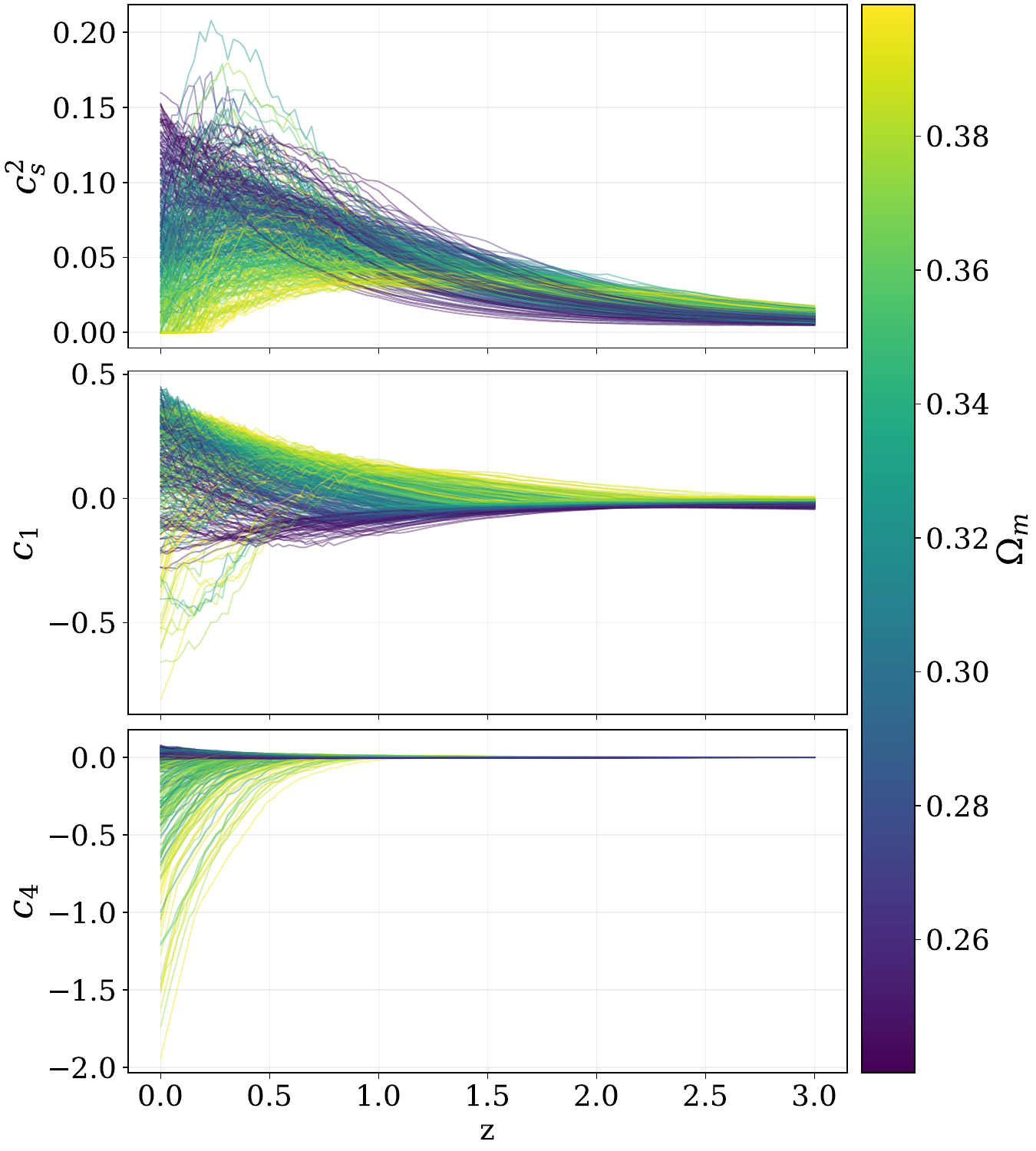}
    \caption[Evolution of the estimated counterterm, $c_1$, $c_4$, and $c_s^2$, obtained from fits to 400 cosmologies.]{Evolution of the estimated counterterm, $c_1$, $c_4$, and $c_s^2$, obtained from fits to 400 cosmologies. Each line corresponds to a different cosmology and is color-coded according to $\Omega_m$. }
    \label{fig:counterterms_vs_z}
\end{figure}
In Fig.~\ref{fig:kfail_vs_z}, we show the evolution of $k_{\rm fail}(z)$ for 400 cosmologies, color-coded by $\Omega_m$. We find a strong dependence on $\Omega_m$ relative to other cosmological parameters that have smaller impact. Lower-$\Omega_m$ cosmologies remain accurate up to larger wavenumbers. This behavior is consistent with the slower growth of structure in low-$\Omega_m$ cosmologies, where perturbation theory is valid for longer.
The lines flatten when they approach the maximum wavenumber used in \symeft ($k_{\text{max}}=3.3 h Mpc^{-1}$). This is not a physical feature but a consequence of the finite range used.

Figure \ref{fig:counterterms_vs_z} shows the redshift dependence of the three counterterms $c^2_s(z)$, $c_1(z)$ and $c_4(z)$, obtained by minimizing the fit to mock $P(k)$ measurements, colour-coded according to $\Omega_m$. As with $k_{\text{fail}}$, we find a strong dependence on $\Omega_m$, as expected, because this scale affects the counterterms chosen as the best fit per model.
All three counterterms vary smoothly with redshift, so choosing an analytical function is reasonable.

\begin{figure*}[!t]
    \centering

    \subfloat[$z=0.0$]{
        \includegraphics[width=0.48\textwidth]
        {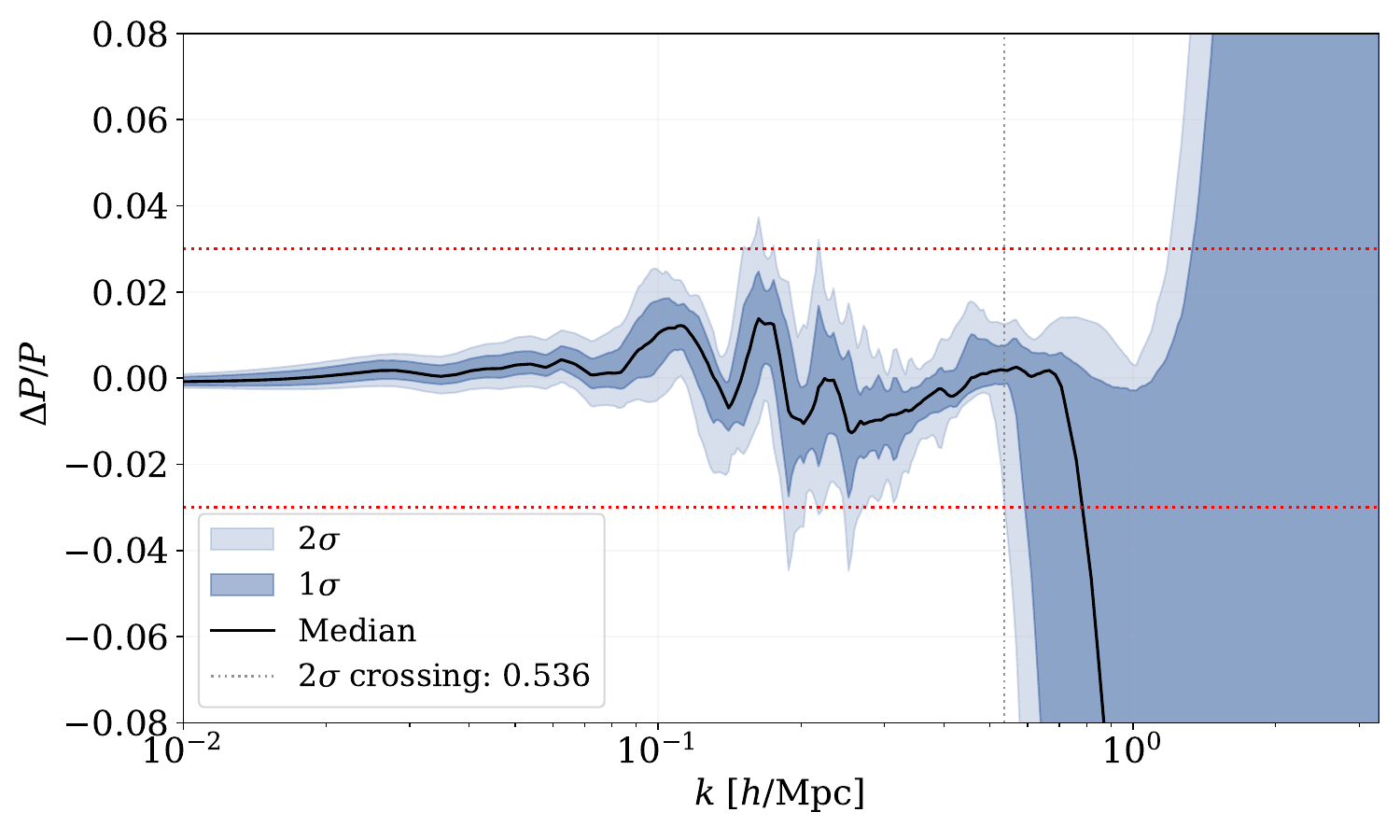}
        \label{fig:kfail_z0}
    }
    \hfill
    \subfloat[$z=1.0$]{
        \includegraphics[width=0.48\textwidth]
        {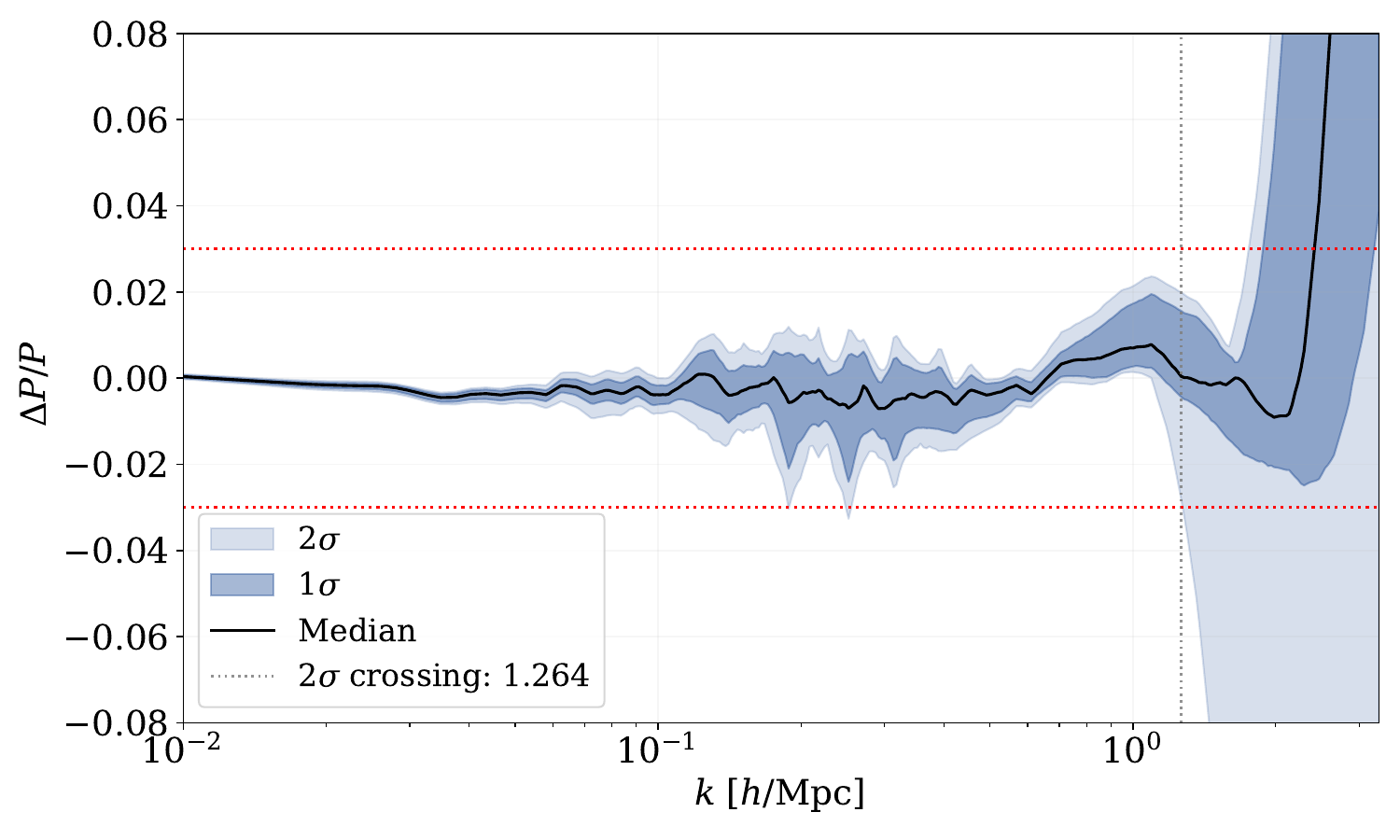}
        \label{fig:kfail_z1}
    }

    \caption[Plot of the 2-loop \symeft\ relative error compared with \syren.]{
        Plot of the 2-loop \symeft\ relative error compared with \syren at two redshifts.
        We show the median error (black, solid) and the
        $1\sigma$ and $2\sigma$ regions in green and yellow, respectively,
        for 400 cosmologies. The horizontal dashed lines mark the $3\%$ threshold. The grey dashed line marks the scale at which the edge of the $2\sigma$ contour crosses the $3\%$ relative error.    }
    \label{fig:kfail_300_cosmologies}
\end{figure*}

Figure~\ref{fig:kfail_300_cosmologies} summarizes the relative error of the two-loop \symeft~ prediction with respect to the \syren~ emulator for 400 cosmologies after fitting the EFT counterterms. The solid black curve shows the median relative error, while the green and yellow shaded regions denote the 1$\sigma$ and 2$\sigma$ scatter, respectively.

At z=0, the median relative error remains close to the adopted 3\% threshold across the fitted wavenumber range. As the redshift increases, the relative error decreases significantly. This behavior is expected for two reasons. First, the matter density field becomes progressively more linear at higher redshifts, improving the agreement between perturbation theory and the nonlinear power spectrum. Second, EFT corrections are proportional to powers of the linear growth factor D(z), so the counterterm contributions become increasingly suppressed at earlier times. Consequently, the two-loop EFTofLSS prediction approaches the linear power spectrum, improving agreement with the nonlinear emulator.

The vertical grey dashed line indicates the wavenumber at which the edge of the 2$\sigma$ region first exceeds the adopted 3\% error threshold. Although we do not use this quantity directly in the subsequent analysis, it provides a conservative estimate of the scale at which the first cosmologies in the emulator parameter space exceed the target accuracy.

To obtain a fast and analytical function of the validity range of EFTofLSS, we apply symbolic regression to model the failure scale 
\begin{align}
    k_{\rm fail}= k_{\rm fail} (\Ast,\Omega_m, \Omega_b, h, n_s, z),
\end{align}
allowing us to evaluate it efficiently during parameter inference.

We generate the training data by estimating $k_{\rm fail}$ over the redshift range $0\leq z\leq 3$. We sample at 80 redshift points: 40 linearly spaced in $[0,1]$ and 40 more linearly spaced in $(1,3]$. 
For each redshift, we evaluate the matter power spectrum on 300 logarithmically spaced wavenumbers in $0.1\,h\,{\rm Mpc}^{-1}<k<3.3\,h\,{\rm Mpc}^{-1}$.
Symbolic regression model is trained on a dataset of 400 cosmologies and validate it on an independent set of 200 cosmologies. We create both datasets using Latin hypercube sampling over the cosmological parameter ranges supported by the \symeft~ and \syren~ emulators.

Following the methodology presented in \symeft \cite{Farakou:2025tuq}, we use the publicly available \texttt{pyoperon} symbolic-regression framework and select the final analytical expression from the Pareto front.
We select the expression that minimizes the relative validation error over the full cosmological parameter space. Although the resulting analytical expression is algebraically complex, our primary objective is predictive accuracy rather than interpretability. Because no theoretical model exists for the functional dependence of $k_{\rm fail}$, we let the symbolic-regression algorithm determine the optimal analytical form directly from the data.

The resulting emulator for the failure scale is given by
\begin{multline}\label{eq:kfail_emulator}
k_{\rm fail} = C_{0} + C_{1} \Big[\left(C_{15} \Omega_m\right)^{\left(C_{16} z + C_{17} n_s\right)^{G_1}} \\
- \left(C_{27} z + C_{28} - C_{29} \Ast\right)\Big] \\
\times\Big[\left(C_{2} \Ast + C_{3} h\right)^{\left(C_{4} \Omega_m\right)^{G_2}} \\
- \left(C_{11} z + C_{12} + C_{13} \Omega_m - C_{14} \Ast\right)\Big]
\end{multline}
with 
\begin{align}
    G_1=& \left(C_{18} z - \left(C_{19} \Omega_b + C_{20} \Omega_m\right)\right) \left(C_{21} z + \log{\left(C_{22} \Omega_m \right)}\right) \\
    &- \left(C_{25} \Ast + C_{26} h\right)+C_{23} + C_{24} n_s \nonumber
\end{align}
and 
\begin{align}
    G_2={C_{10} n_s + C_{8} \Omega_b + C_{9} + \left(C_{6} z + C_{7} h\right) \log{\left(C_{5} \Omega_m \right)}}
\end{align}
where the coefficients $C_i$ are listed below

\[
\begin{aligned}
C_{0} &= 9.7\times10^{-3} &
C_{1} &= 0.9961 &
C_{2} &= 0.579 \\
C_{3} &= -1.316 &
C_{4} &= 0.5003 &
C_{5} &= 17.125 \\
C_{6} &= -1.2092 &
C_{7} &= 7.3446 &
C_{8} &= -37.556 \\
C_{9} &= -9.0604 &
C_{10} &= 3.3605 &
C_{11} &= -0.144 \\
C_{12} &= 1.51564 &
C_{13} &= -0.0845 &
C_{14} &= -0.0728 \\
C_{15} &= 2.25 &
C_{16} &= 0.085 &
C_{17} &= 0.2108 \\
C_{18} &= 2.21 &
C_{19} &= -73.1 &
C_{20} &= 61.81 \\
C_{21} &= 0.1342 &
C_{22} &= 0.93893 &
C_{23} &= -45.122 \\
C_{24} &= 11.28 &
C_{25} &= -2.276 &
C_{26} &= -21.74 \\
C_{27} &= 0.2893 &
C_{28} &= 2.20535 &
C_{29} &= 0.16844
\end{aligned}
\]

\begin{figure}
    \centering
    \includegraphics[width=\linewidth]{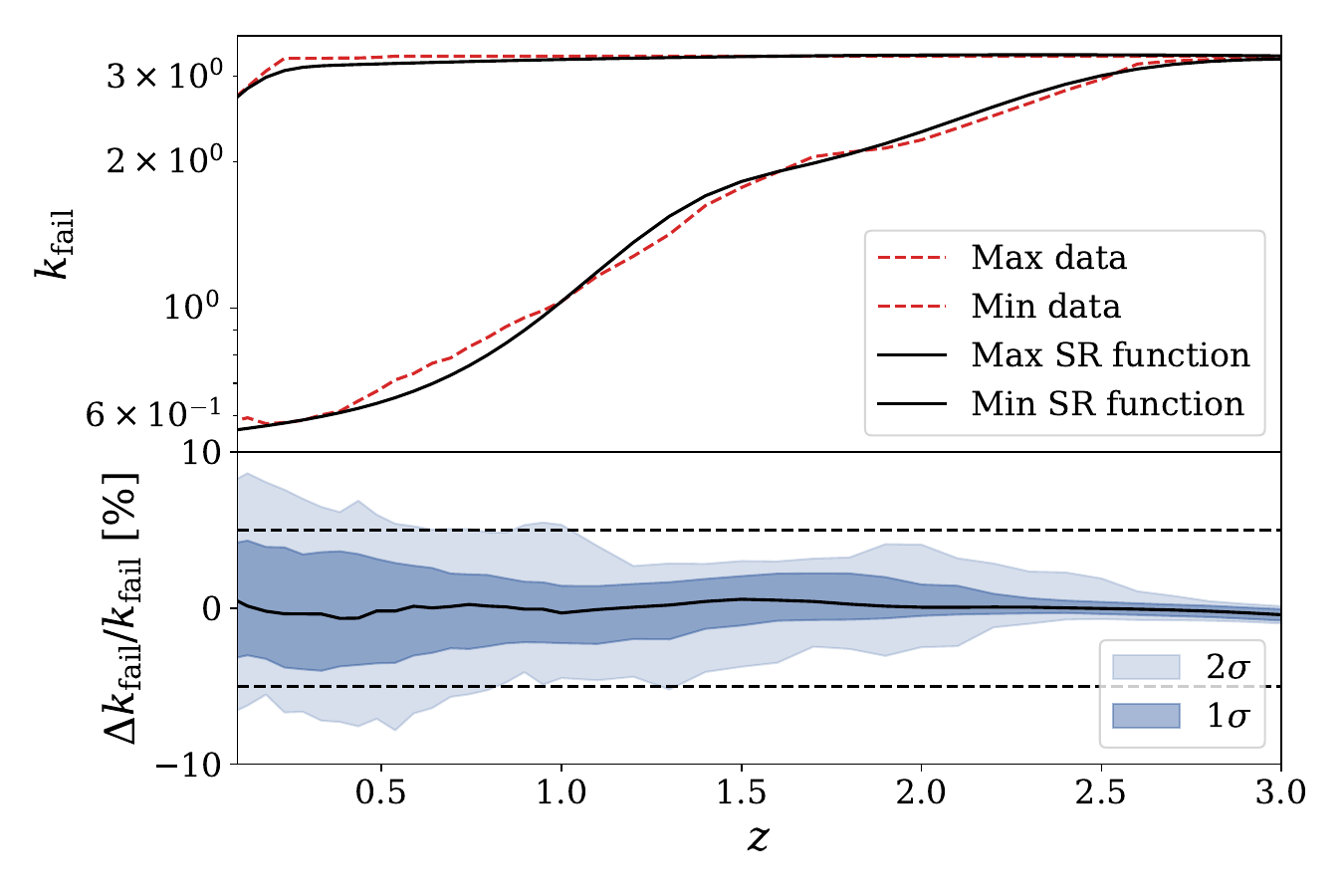}
    \caption[$k_{\rm fail}$ symbolic function and relative error of the emulator. ]{\textit{Top:} Shows the $k_{\rm fail}$ function for two extreme cases of cosmological parameters (solid, black), and the raw data from fitting (dashed, red).
    \textit{Bottom:} Displays the resulting $1\sigma$ and $2\sigma$  emulator $\%$ error for all 400 cosmologies.
The horizontal dashed lines mark the $5\%$ threshold. }
    \label{fig:kfail_error}
\end{figure}

Figure \ref{fig:kfail_error} summarizes the performance of the symbolic emulator, $k_{\rm fail}$. 
The upper panel compares the emulated failure scale with numerically determined values for two cosmologies corresponding to the highest and lowest $k_{\rm fail}$ values across the redshift range. The emulated function is plotted with solid black lines, while the validation data are plotted with dashed lines. In both cases, the emulator accurately reproduces the numerical results over the entire redshift range.
The bottom plot shows the $k_{\rm fail}$ emulator relative error across all cosmologies, within 5\% and 10\% at 1$\sigma$ and 2$\sigma$, respectively. 
As expected, the emulator's accuracy increases with redshift, because of the increasing fraction of cosmologies that reach $k_{\rm max}$ and stay flat after that.  
Baryonic feedback modifications to the data are expected to modify the estimated $k_{\rm fail}$, for discussion see Sec. \ref{sec:baryonic_mocks_pk}.

\section{Free and fixed cosmology}

\begin{figure}
    \centering
    \includegraphics[width=\linewidth]{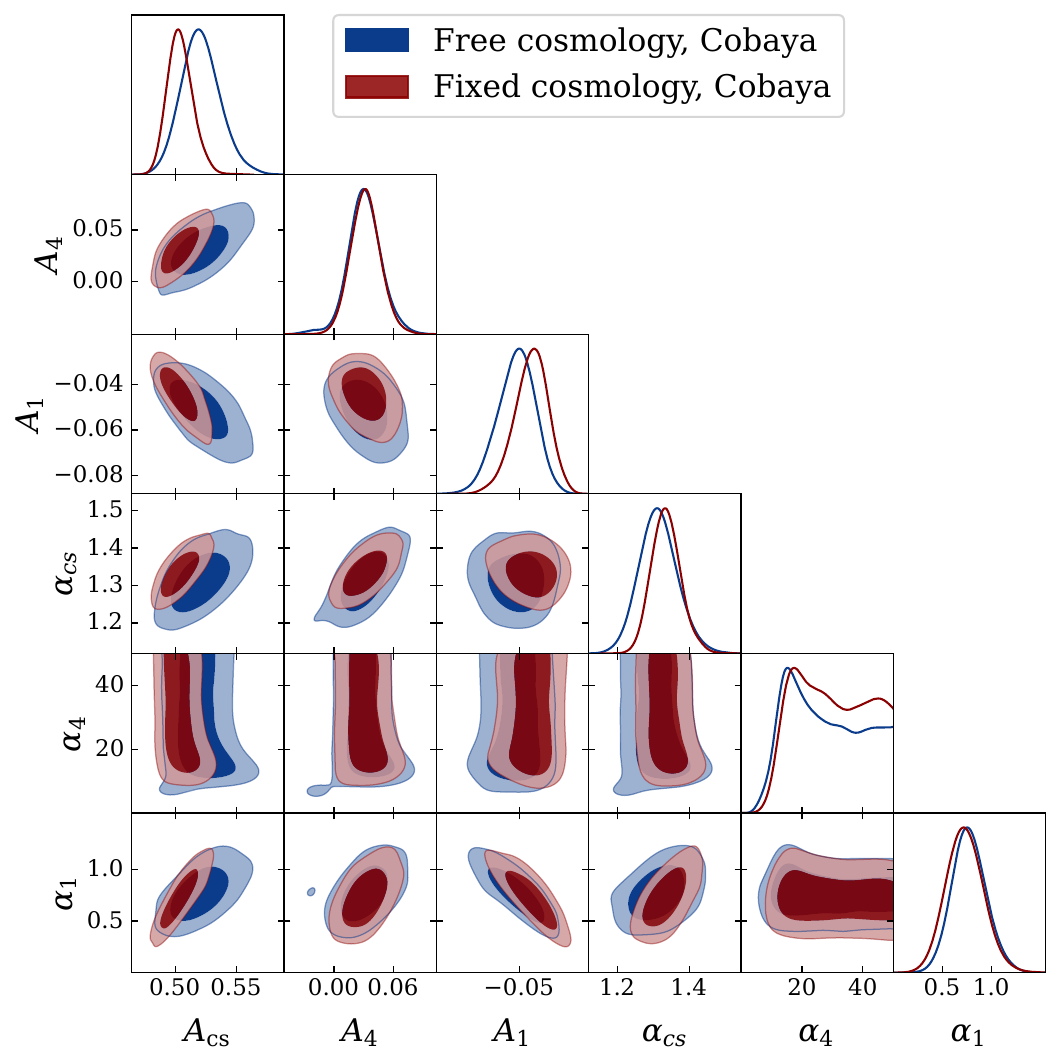}
    \caption[Contour plots assuming counterterms have a \textbf{single power-law} dependence in redshift.]{Contour plots of the 2-loop EFTofLSS counterterms, fitting to mock data with fixed cosmological parameters (blue contours), and varying the cosmological parameters (red contours). }
    \label{fig:fix_free_1pl}
\end{figure}

To assess the impact of the cosmological model, we perform two MCMC analyses. In the first, we fix the cosmological parameters to their fiducial values and vary only the counterterms, with the prior distribution shown in Table~\ref{tab:prior_eft} used throughout the paper. In the second case, both the cosmological and EFT parameters are allowed to vary simultaneously. Figure~\ref{fig:fix_free_1pl} shows the resulting posterior distributions. We find that the two sets of contours agree well, indicating that the inferred counterterms are robust to variations in the cosmological parameters. Small shifts are present, particularly for $A_{\rm cs}$ and $A_1$. These are expected because the two analyses employ slightly different likelihoods. In the second analysis, we recompute the maximum wavenumber included in the likelihood, $k_{\rm fail}$, at each MCMC step as the cosmological parameters vary. In contrast, in the first analysis we keep it fixed at its fiducial value.
The agreement between the two analyses indicates that the cosmology dependence of the $k_{\rm fail}$ scale and the resulting variation in the number of Fourier modes entering the likelihood in Eq.~\eqref{eq:likelihood}, do not produce substantial shifts in the inferred EFT counterterms within the parameter range explored here.

\begin{table}
\centering
\begin{tabular}{lc}
\hline
Parameter & \space Prior range  \\
\hline
\hline
$A_{cs}$ & $(0,5)$  \\
\hline
$A_{4}$ & $(-5,5)$   \\
\hline
$A_{1}$ & $(-5,5)$ \\
\hline
$\alpha_{cs}$ & $(0,20)$ \\
\hline
$\alpha_{4}$ & $(0,20)$ \\
\hline
$\alpha_{1}$ & $(0,20)$ \\
\hline
$A_{\rm syren}$ & $(0,2)$   \\
\hline
\end{tabular}
\caption{Uniform prior distribution of the EFT counterterms and $A_{\rm syren}$. }
\label{tab:prior_eft}
\end{table}

\section{Mock Baryonic boost}
\label{sec:baryonic_mocks}

\begin{figure*}
    \centering
    \includegraphics[width=\linewidth]{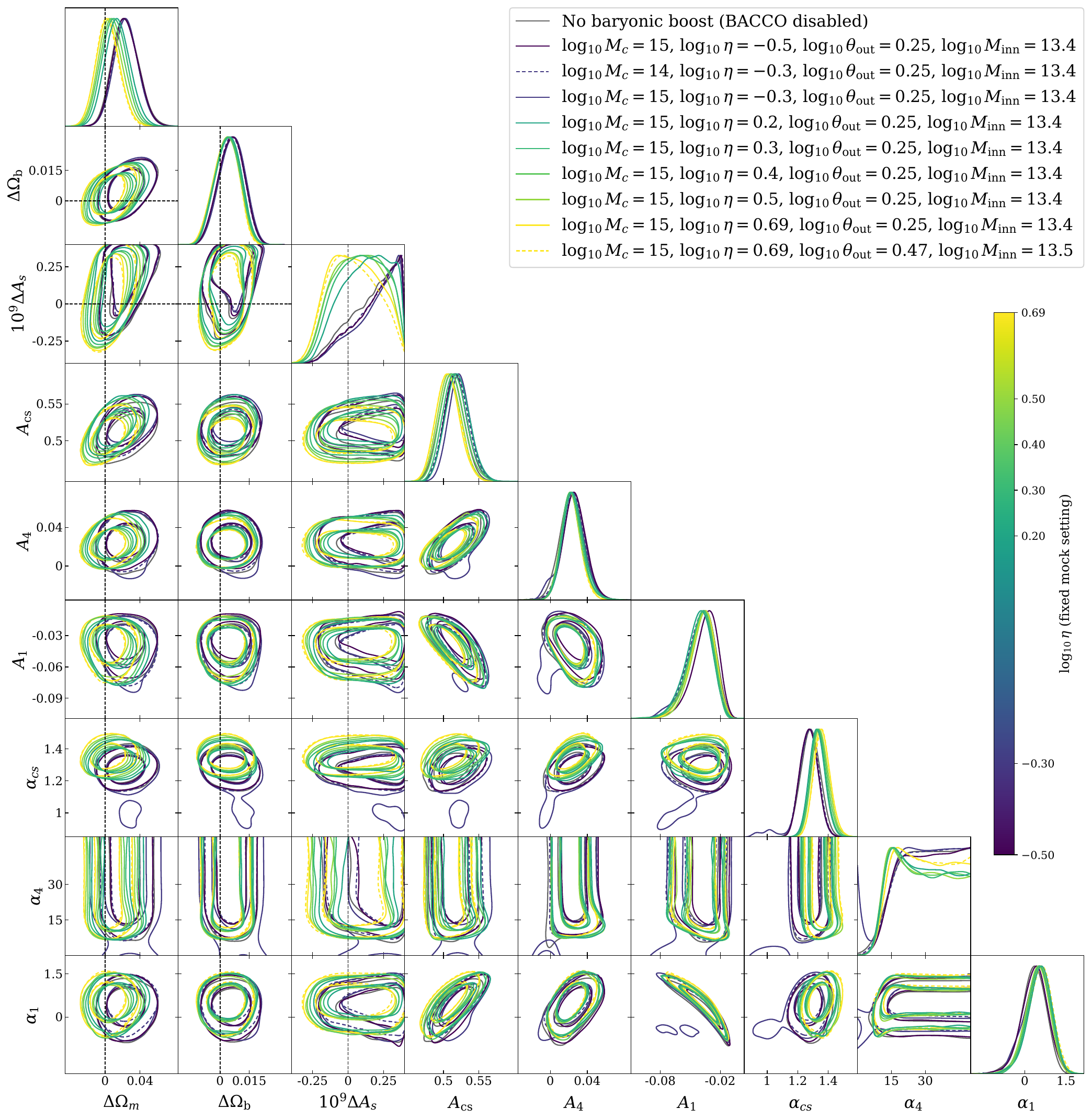}
    \caption[]{Posterior distributions of the 2-loop EFTofLSS counterterm parameters and cosmological parameter shifts ($\Delta X = X - X^{\rm fid}$) obtained from the matter-power-spectrum mock analysis, for a range of BACCO baryonic feedback settings. Each coloured solid contour corresponds to a different value of $\log_{10}\eta$, as indicated by the color bar, with all other BACCO parameters fixed. The dashed contour shows a model with the same $\log_{10}\eta = 0.69$ but with different values of $\log_{10}\theta_{\rm out}$ and $\log_{10}M_{\rm inn}$, illustrating the sensitivity to these secondary parameters. The grey curve shows the reference case with no baryonic boost (BACCO disabled). Dashed lines indicate the fiducial input cosmology. Progressively stronger feedback (larger $\log_{10}\eta$) shifts the posteriors of both the EFT counterterm amplitudes and their redshift-evolution parameters, with the cosmological parameter shifts remaining broadly consistent with the fiducial values. With fixed $\log_{10}\beta=-0.22$, $\log_{10}M_{1,z=0}^{\rm cen}=10.5$ and $\log_{10}\theta_{\rm inn}=-0.86$
    
}
    \label{fig:many_mock_baryon}
\end{figure*}

In this appendix, we investigate in more detail how the EFT counterterms respond to baryonic feedback, complementing the matter-power-spectrum analysis presented in Sec.~\ref{sec:baryonic_mocks_pk}. While the main text established that the counterterms can partially absorb the suppression induced by baryonic feedback, we extend this test here by scanning a wider range of BACCO baryonic feedback settings, varying $\log_{10}\eta$ systematically while keeping the remaining BACCO parameters fixed.
Figure~\ref{fig:many_mock_baryon} shows the resulting posterior distributions of both the EFT counterterms and the cosmological parameter shifts for the full suite of baryonic feedback models. The constraints shift progressively as $\log_{10}\eta$ increases, reflecting the growing impact of baryonic feedback on the nonlinear matter power spectrum. Notably, for low values of $\log_{10}\eta$, we observe a bias in the recovered $\Omega_m$ of approximately $1.5\sigma$. This may reflect the power-law parametrization adopted for the redshift dependence of the counterterms, which may not provide enough flexibility to simultaneously capture the redshift-dependent suppression characteristic of weak baryonic feedback models.

\begin{figure*}[!htbp]

    \subfloat[Cosmological parameters]{
        \includegraphics[width=0.45\textwidth]{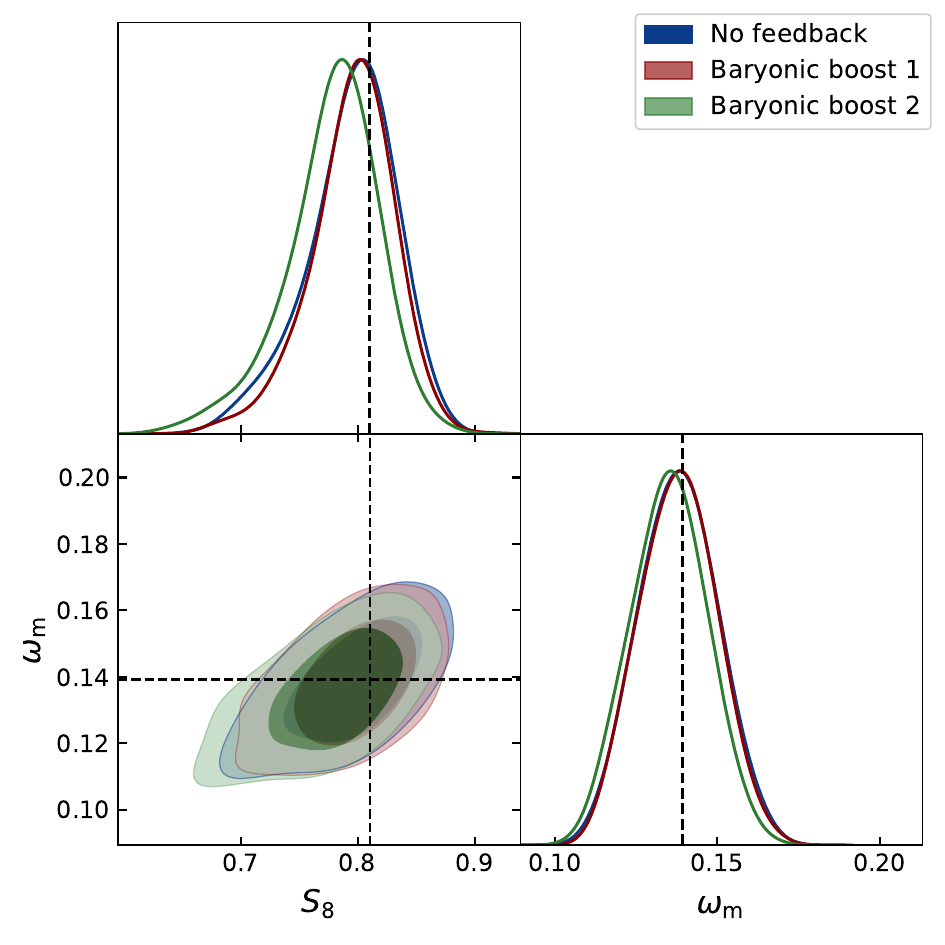}
        \label{fig:baryons_triangle_S8_Omega_m_ell_2000}
    }
    \hfill
    \subfloat[Counterterms]{
        \includegraphics[width=0.45\textwidth]{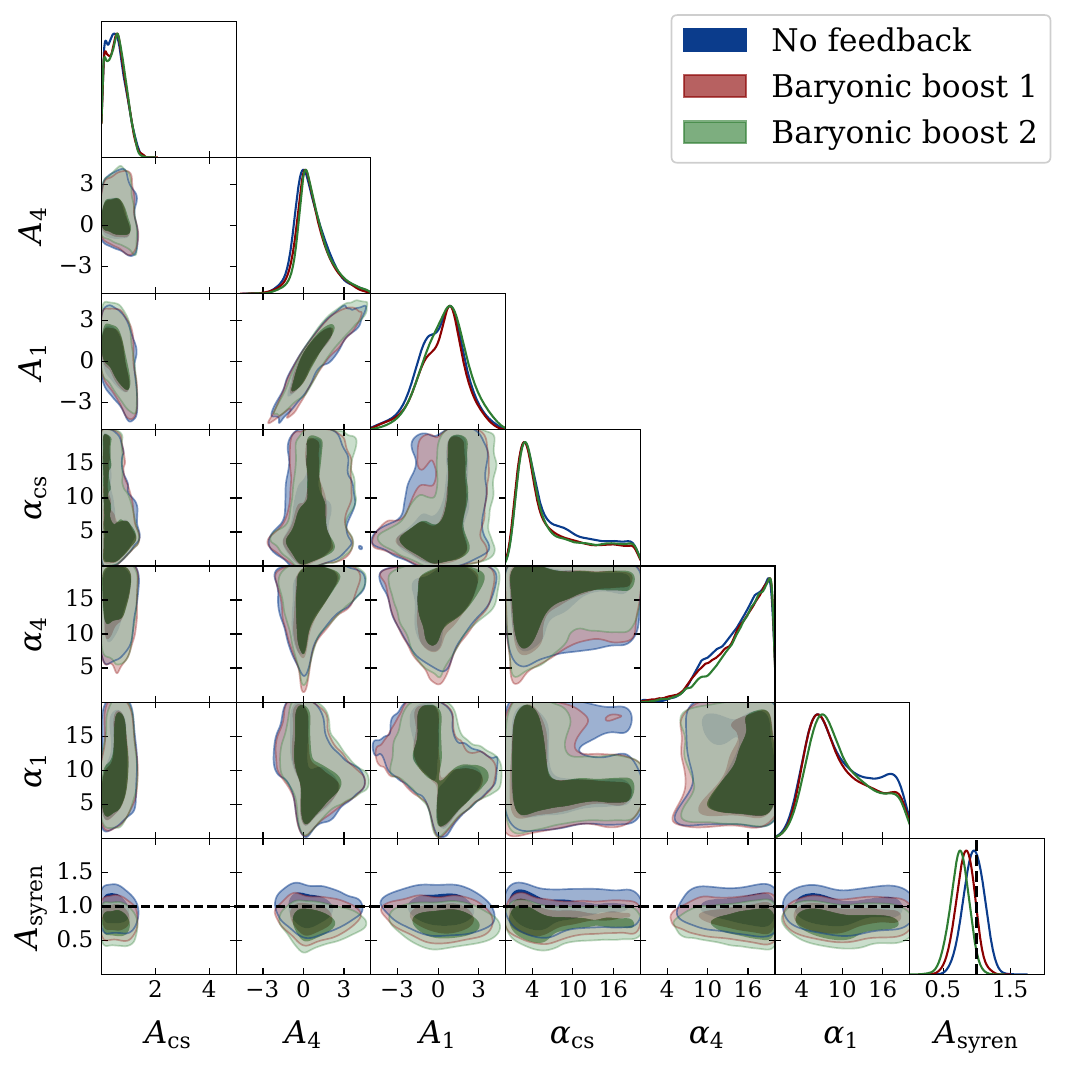}
        
    }

    \caption[Posterior distributions of the cosmological parameter  using mock data.]{\textit{Mock data DES Y3.} Posterior distributions obtained from the DES Y3 mock analysis for various baryonic boost models. Left: cosmological constraints in the $S_8$--$\omega_m$ plane. Right: posterior distributions of the EFTofLSS parameters and $A_{\rm syren}$. Posterior of noiseless mock with no baryonic feedback (blue), BACCO Boost 1 (red), and BACCO Boost 2 (green). The dashed lines in the top panel indicate the input mock cosmology.}
    \label{fig:des_mock_baryon}
\end{figure*}

To assess whether this bias is of practical concern for weak-lensing analyses, we repeat the test using mock DES Y3 cosmic-shear data for three representative baryonic feedback models: no feedback, BACCO Boost 1, and BACCO Boost 2. The results are shown in Fig.~\ref{fig:des_mock_baryon}. In all three cases, the true input cosmology remains within the $1\sigma$ posterior contours, indicating that our pipeline does not produce biased cosmological constraints at the precision level of current weak-lensing surveys. This is because the statistical uncertainties in the DES Y3 data are substantially larger than those of the idealized matter power spectrum mocks used in Sec.~\ref{sec:baryonic_mocks_pk}, therefore, the shifts shown in Fig.~\ref{fig:many_mock_baryon} fall well within the posterior widths of the cosmic-shear analysis.

\bibliographystyle{apsrev4-2}
\bibliography{lens_EFT_biblio} 

\end{document}

%% file: packages.tex
\usepackage[titletoc,toc,title]{appendix}
\usepackage{mathtools}
\usepackage{amsmath, amsfonts,bm}
\usepackage[utf8]{inputenc}
\usepackage{xcolor}
\usepackage{graphicx}
\usepackage{float}
\usepackage{subfig}
\usepackage{comment}
\usepackage{caption}

\usepackage{tikz}
\usetikzlibrary{arrows.meta, positioning, shapes.geometric}
\newcommand\myshade{85}
\colorlet{mylinkcolor}{RoyalPurple}
\colorlet{mycitecolor}{WildStrawberry}
\colorlet{myurlcolor}{BlueViolet}
\usepackage{orcidlink}

\usepackage[normalem]{ulem}

\usepackage[capitalise]{cleveref}

\hypersetup{
  linkcolor  = mylinkcolor!\myshade!black,
  citecolor  = mycitecolor!\myshade!black,
  urlcolor   = myurlcolor!\myshade!black,
  colorlinks = true,
}

\DeclareMathAlphabet{\mathup}{OT1}{\familydefault}{m}{n}

\renewcommand\vec[1]{\bm{#1}}

\newcommand{\be}{\begin{equation}} 
\newcommand{\ee}{\end{equation}}

\usepackage{array}
\newcommand{\PreserveBackslash}[1]{\let\temp=\\#1\let\\=\temp}
\newcolumntype{C}[1]{>{\PreserveBackslash\centering}p{#1}}
\newcolumntype{R}[1]{>{\PreserveBackslash\raggedleft}p{#1}}
\newcolumntype{L}[1]{>{\PreserveBackslash\raggedright}p{#1}}

\usepackage{multirow}
\usepackage{bm}

%% file: defs.tex

\newcommand{\planck}{Planck}

\newcommand{\lcdm}{$\Lambda$CDM}

\newcommand{\wowacdm}{$w_0w_a$CDM}

\newcommand{\Cobaya}{\texttt{cobaya}}

\newcommand{\IR}[2]{ {[#1]_{\|#2}}}
\newcommand{\syren}{\texttt{Syren-New }}
\newcommand{\symeft}{\texttt{SymEFT }}

\newcommand{\Ast}{ \tilde{A}_s}

\newcommand{\class}{\texttt{CLASS}}

\crefname{equation}{Eq.}{Eqs.}
\crefname{section}{Section}{Sections}
\crefname{figure}{Fig.}{Figs.}
\crefname{table}{Table}{Tables}
\crefname{appendix}{Appendix}{Appendices}
\Crefname{figure}{Figure}{Figures}
\Crefname{equation}{Equation}{Equations}
\Crefname{section}{Section}{Sections}
\Crefname{table}{Table}{Tables}

\def\tpdf#1{\texorpdfstring{#1}{Lg}}

\definecolor{llgray}{gray}{0.93}
\definecolor{lgray}{gray}{0.83}
\definecolor{deepmagenta}{rgb}{0.8, 0.0, 0.8}
\definecolor{ballblue}{rgb}{0.13, 0.67, 0.8}
\definecolor{celestialblue}{rgb}{0.29, 0.59, 0.82}
\definecolor{RedWine}{rgb}{0.743,0,0}
\definecolor{DarkGreen}{rgb}{0,0.6,0}

\usepackage{fontawesome5}
\newcommand{\github}[1]{\href{#1}{\faGithub}
}